\documentclass[a4paper,reqno]{amsart}
\usepackage{amssymb,bm}
\usepackage{graphicx,tikz}
\usepackage[hidelinks]{hyperref}
\usepackage{mathrsfs}

\usepackage{xcolor}
\usepackage{hyperref}

\definecolor{RefBlue}{RGB}{0,125,165}

\hypersetup{
	colorlinks=true,
	linkcolor=RefBlue,
	citecolor=RefBlue,
	urlcolor=RefBlue
}

\numberwithin{equation}{section}
\newtheorem{theorem}{Theorem}[section]
\newtheorem{lemma}[theorem]{Lemma}

\theoremstyle{definition}
\newtheorem{definition}[theorem]{Definition}
\DeclareMathOperator{\supp}{supp}
\DeclareMathOperator{\meas}{meas}
\DeclareMathOperator{\diam}{diam}

\newtheorem{remark}[theorem]{Remark}
\allowdisplaybreaks[1]

\title[Super power-law dynamical localization ]
  {Super power-law long time dynamical localization for  nonlinear disordered Schr\"odinger equation }

\author[L.~F. Mi]{Lufang Mi}
\address{College of Science, Shandong University of Aeronautics,
  Shandong 256600, P.R. China}
\email{milufang@126.com}

\author[Y.~T. Sun]{Yingte Sun*}
\address{School of Mathematics, Yangzhou University,
  Yangzhou 225000, P.R. China}
\email{sytsts@163.com}

\author[P.~Z. Wang]{Peizhen Wang}
\address{School of Mathematics, Sichuan University, Chengdu 610064, P.R. China}
\email{pzw@scu.edu.cn}

\author[J. Zhao]{Juan Zhao}
\address{School of Mathematical Sciences, Xinjiang Normal University,
  Urumqi 830017, China}
\email{ksc@mail.dlut.edu.cn}

\thanks{This work was supported by the National Natural Science Foundation
of China (12371241, 12571195), the Natural Science Foundation of
Shandong Province (ZR2023MA032), the Natural Science Foundation of Liaoning
Province (2025-MS-002), and the Natural Science Foundation of Xinjiang
Uygur Autonomous Region (2026D01B100).}

\hypersetup{
  pdftitle={A long-time bound on the second moment for the discrete nonlinear
    Schr\"odinger equation with a random potential},
  pdfauthor={Lufang Mi, Yingte Sun, Juan Zhao}
}

\begin{document}

\begin{abstract}
In this paper, we study the long-time dynamical localization of the one-dimensional discrete nonlinear Schr\"odinger equation with random or quasi-periodic potentials in the weakly nonlinear regime. For both classes of potentials, we prove that the second moment of solutions with localized initial data remains uniformly bounded on time scales that are super-power-law in the inverse strength of the nonlinearity.
\end{abstract}

\maketitle

\section{Introduction and main result}

\subsection{Introduction}
Anderson localization, first discovered by Anderson
\cite{Anderson58} in 1958, is a fundamental phenomenon in
condensed matter physics in which disorder suppresses particle
diffusion. From a dynamical point of view, it manifests itself
in the fact that an initially localized wave packet remains
localized for all time under the evolution generated by a
random Schr\"odinger operator. Consider the linear Anderson
model on $\mathbb Z$,
\[
(\mathcal{H}_0u)_j=v_ju_j+\varepsilon_1(u_{j-1}+u_{j+1}),
\qquad j\in\mathbb Z,
\]
where the $v_j$ are independent random variables. The
dynamical localization \cite{AizenmanGraf98} implies that
\begin{equation}\label{eq:linear-dynamical-localization}
	\mathbb E\!\left[
	\sup_{t\in\mathbb R}\sum_{j\in\mathbb Z}
	j^2\bigl|(e^{-\mathrm i tH_0}u_0)_j\bigr|^2
	\right]
	\leq C\sum_{j\in\mathbb Z}(1+j^2)|(u_0)_j|^2
\end{equation}
for any fixed initial state $u_0$ with finite second moment. In other words, the second moment of the solution
to the corresponding linear Schr\"odinger equation remains
uniformly bounded in time almost surely.

The situation becomes considerably more complicated in the
presence of nonlinearity. Nonlinear Schr\"odinger equations
with random potentials arise naturally as mean-field models
of interacting particles in disordered Bose-Einstein
condensates \cite{Shapiro07}, where the nonlinearity accounts
for particle-particle interactions. The study of Anderson
localization in nonlinear systems is thus closely related
to the question of localization in interacting disordered
systems. Unlike in the linear case, nonlinearity couples
the localized Anderson modes, thereby providing a mechanism
for wave-packet spreading.

In their seminal work, Flach-Krimer-Skokos
\cite{FlachKrimerSkokos09} predicted that an initially
localized wave packet eventually exhibits subdiffusive
spreading in different regimes of nonlinear strength, with
its second moment growing as $t^{1/3}$. Of particular interest
is the weakly nonlinear regime, in which the wave packet is
predicted to retain its localization over a long time interval
before entering the subdiffusive regime. The duration of this
localization stage increases as the nonlinear strength
decreases. From a mathematical point of view, this prediction
naturally raises the question of whether the second moment
of the wave packet remains uniformly bounded on long time
scales in the weakly nonlinear regime.

Despite extensive investigations in the physics literature,
the spreading of wave packets in nonlinear disordered systems
remains poorly understood mathematically. Bourgain-Wang
\cite{BourgainWang07} established an arbitrarily small
power-law upper bound on the growth of the second moment
under the assumption that the nonlinear coefficient is
sufficiently small and decays polynomially in space.
For the standard nonlinear Anderson model, however, establishing
comparable diffusion bounds remains a fundamental problem.
In particular, a rigorous description of the predicted
subdiffusive dynamics remains largely open.

Regarding the persistence of localization in the weakly
nonlinear regime, Wang-Zhang \cite{WangZhang09}
established long-time Anderson localization for general
$\ell^2$ initial data on arbitrarily long power-law time
scales by constructing spatial barriers that impede mass
transport. Cong-Shi-Zhang \cite{CongShiZhang21}
extended this result to a super power-law time scale. Long-time localization in higher-dimensional
random lattices was subsequently studied by Cong-Shi-Wu \cite{CongShiWu24}. These results concern the
control of the mass outside a spatial region,
$$
\sum_{|j|>R}|q_j(t)|^2,
$$
rather than the second moment
$$
m_2(t):=\sum_{j\in\mathbb Z}j^2|q_j(t)|^2,
$$
which is a central quantity in the study of wave-packet
spreading. The essential difficulty is that even a small
amount of mass may contribute substantially to the second
moment if it propagates sufficiently far from the origin.
Consequently, the control of the mass beyond a spatial
barrier does not directly imply the boundedness of the
second moment.

Compared with the random setting, considerably less is known about long-time localization for nonlinear Schrödinger equations with quasi-periodic potentials. Cong-Shi-Wang \cite{CSW25} extended the spatial barrier approach to the quasi-periodic setting on $\mathbb{Z}^d$ and established localization of general $\ell^2$ initial data on arbitrarily long polynomial time scales by controlling mass transport across spatial barriers. For the nonlinear Maryland model on higher-dimensional lattices, Cong-Sun-Zhang-Zhao \cite{CSZZ}, exploiting the explicit diagonalization of the underlying linear Maryland operator, established the persistence of localization for sufficiently localized initial data on arbitrarily long polynomial time scales.

In the present paper, we study long-time dynamical localization for one-dimensional discrete nonlinear Schr\"odinger equations with random and quasi-periodic potentials. For both classes of potentials, we prove that the second moment of an initially localized wave packet remains uniformly bounded on super-polynomial time scales in $(\varepsilon_1+\varepsilon_2)^{-1}$, where $\varepsilon_1$ and $\varepsilon_2$ denote the hopping and nonlinear coefficients, respectively. In the random setting, the result holds with high probability, simultaneously for all normalized initial data with finite second moment. In the quasi-periodic setting, we establish analogous bounds on a large-measure set of frequencies, as well as an almost-everywhere result in the phase-frequency parameter space. In particular, \textbf{our result  provides rigorous support for the long-lived localization stage predicted by Flach-Krimer-Skokos \cite{FlachKrimerSkokos09}}.

We also mention a line of work that uses Kolmogorov-Arnold-Moser (KAM) theory to construct localized solutions of nonlinear disordered  Schr\"odinger equations. These solutions exhibit exponential or power-law spatial decay uniformly in time. In random settings, such constructions were obtained by Bourgain-Wang~\cite{BW08} and Liu-Wang~\cite{LW24}. For quasi-periodic models, Geng-Zhao~\cite{GZ13} and Geng-You-Zhao~\cite{GYZ14} treated the one-dimensional case, while Shi-Wang~\cite{SW26,SW2026} obtained results in higher dimensions. The essential restriction is that these constructions establish localization only for initial data in a set of very small measure.

\subsection{Model and main theorem}

We consider the one-dimensional discrete nonlinear Schr\"odinger equation
\begin{equation}\label{eq}
	\mathrm i\dot q_j
	=v_jq_j+\varepsilon_1(q_{j-1}+q_{j+1})
	+\varepsilon_2|q_j|^2q_j,
	\qquad j\in\mathbb Z,
\end{equation}
where $\varepsilon_1,\varepsilon_2\in\mathbb R$ are the hopping and nonlinear coefficients, respectively. We consider two classes of disordered  potentials $v=(v_j)_{j\in\mathbb Z}$:

\textbf{(i) Random potentials}: the $v_j$ are independent real-valued random variables.

\textbf{(ii) Quasi-periodic potentials}: the potential is of the form
$$
v_j=\cos(\theta+j\omega),\qquad j\in\mathbb Z,
$$
where $\theta$ and $\omega$ denote the phase and frequency, respectively.

For both classes of potentials, our aim is to establish the uniform boundedness of the second moment
$$
m_2(t):=\sum_{j\in\mathbb Z}j^2|q_j(t)|^2
$$
on super power-law time scales in the small-coupling regime.

Let $\|\cdot\|_2$ denote the standard norm on $\ell^2(\mathbb Z)$. To characterize the spatial localization of wave packets, we introduce the weighted sequence space \begin{equation}\label{eq:space} \mathcal H_1 :=\left\{q\in\ell^2(\mathbb Z): \sum_{j\in\mathbb Z}(1+j^2)|q_j|^2<\infty\right\}, \end{equation} equipped with the norm $$ \|q\|_{\mathcal H_1} :=\left(\sum_{j\in\mathbb Z}(1+j^2)|q_j|^2\right)^{1/2}. $$ For $q\in\ell^2(\mathbb Z)$ and $R\geq0$, 
we denote by 
\begin{equation}\label{eq:tail-mass} \mathcal M_{>R}(q) :=\sum_{|j|>R}|q_j|^2 \end{equation} 
the mass of the wave packet outside the interval $[-R,R]$. 
The equation \eqref{eq} conserves the total mass: \begin{equation}\label{eq:mass-conservation} \sum_{j\in\mathbb Z}|q_j(t)|^2 =\sum_{j\in\mathbb Z}|q_j(0)|^2, \qquad t\in\mathbb R. \end{equation} 
We now state our main results for the two classes of potentials.
\subsubsection{Random potentials}

We first assume that
$v=(v_j)_{j\in\mathbb Z}$ consists of independent
random variables uniformly distributed on $[0,1]$.
Let $\mathbb P$ denote the corresponding product
probability measure on $[0,1]^{\mathbb Z}$.

Our first main result is the following.

\begin{theorem}[Random potentials]
	\label{thm:random}
	
		Fix $0<\alpha<1/100$. There exists
	$\varepsilon_0=\varepsilon_0(\alpha)\in(0,e^{-e})$ such that,
	whenever $\varepsilon_1,\varepsilon_2>0$ and
	$\varepsilon=\varepsilon_1+\varepsilon_2<\varepsilon_0$,
	with probability at least $$1-\varepsilon^{\alpha/3}$$
	with respect to the random potential $v$, the following
	estimate holds simultaneously for all solutions of
	\eqref{eq} with $\|q(0)\|_{\mathcal H_1}\leq 1$:
	\begin{equation}\label{eq:time}
		\sup_{|t|\leq T_\varepsilon}
		\|q(t)\|_{\mathcal H_1}\leq11 	\|q(0)\|_{\mathcal H_1},
		\qquad
		T_\varepsilon
		=\exp\!\left(\frac{|\ln\varepsilon|^2}
		{6000\ln|\ln\varepsilon|}\right).
	\end{equation}

\end{theorem}

\subsubsection{Quasi-periodic potentials}

We consider the quasi-periodic potential
\begin{equation}\label{eq:quasiperiodic-potential}
	v_j=\cos(\theta+j\omega),
	\qquad j\in\mathbb Z,
\end{equation}
where $(\theta,\omega)\in\mathbb T^2$ and
$\mathbb T=\mathbb R/(2\pi\mathbb Z)$.
We denote by $\operatorname{mes}$ the normalized
Lebesgue measure on $\mathbb T$ or $\mathbb T^2$.

Fix $0<\mu,\alpha<1/2$. For $0<\varepsilon<1$, set
\begin{equation}\label{eq:qp-parameters}
	L=|\ln\varepsilon|,
	\qquad M=\lfloor L^\mu\rfloor,
	\qquad N=M^2,
\end{equation}
and define
\begin{equation}\label{eq:qp-time}
	T_\varepsilon=\exp\left(\frac14 LM\right),
	\qquad
	\nu_\varepsilon=N^2\varepsilon^{(M+2)/2}.
\end{equation}
Let
\begin{equation}\label{eq:admissible-phases}
	\Theta_\varepsilon
	=\left\{
	\theta\in\mathbb T:
	\min\{|\sin\theta|,|\cos\theta|\}
	\geq\varepsilon^{\alpha/2}
	\right\}.
\end{equation}

\begin{theorem}[Quasi-periodic potentials]
	\label{thm:quasiperiodic}
	There exist constants $\varepsilon_0,c,C>0$
	such that, for every $0<\varepsilon<\varepsilon_0$,
	there exists a measurable set
	$G_\varepsilon\subset\Theta_\varepsilon\times\mathbb T$
	whose frequency sections
	\[
	G_\varepsilon(\theta)
	:=\{\omega\in\mathbb T:
	(\theta,\omega)\in G_\varepsilon\}
	\]
	satisfy
	\begin{equation}\label{eq:qp-probability}
		\operatorname{mes}
		\bigl(\mathbb T\setminus G_\varepsilon(\theta)\bigr)
		\leq \exp\left(-cL^{1-\mu}\right)
	\end{equation}
	for every $\theta\in\Theta_\varepsilon$.
	
	For every $(\theta,\omega)\in G_\varepsilon$,
 with
	$|\varepsilon_1|+|\varepsilon_2|\leq\varepsilon$,
	and every initial datum $q(0)\in\mathcal H_1$
	with $\|q(0)\|_{\mathcal{H}_1}\leq1$, the solution of
	\eqref{eq} satisfies

	\begin{equation}\label{eq:qp-stability}
		\sup_{|t|\leq T_\varepsilon}
	\|q(t)\|_{\mathcal H_1}\leq11 	\|q(0)\|_{\mathcal H_1}.
	\end{equation}
\end{theorem}

\begin{remark}\label{rem:qp}\
	
$\bullet$	For sufficiently small $\varepsilon$, we have
\begin{equation}\label{eq:qp-time-lower}
	T_\varepsilon
\geq\exp\left(
\frac18|\ln\varepsilon|^{1+\mu}
\right).
\end{equation}

	Thus, Theorem \ref{thm:quasiperiodic}
	establishes the uniform boundedness of the
	second moment on super power-law time scales
	in $\varepsilon^{-1}$.
	Note that the good parameter set $G_\varepsilon$
	is independent of the initial data and the
	coupling coefficients.
	
$\bullet$	Since
$$
	\operatorname{mes}
	(\mathbb T\setminus\Theta_\varepsilon)
	\leq C\varepsilon^{\alpha/2},
$$
from Fubini's theorem,	it follows from \eqref{eq:qp-probability} that
$$
	\operatorname{mes}
	(\mathbb T^2\setminus G_\varepsilon)
	\leq \exp\left(
	-c'|\ln\varepsilon|^{1-\mu}
	\right)
$$
	for some constant $c'>0$.
	
\end{remark}

\subsection{Comment on our proof}\

$\bullet$
The main ingredients of our proofs are local
Birkhoff normal forms, spatial barrier arguments,
and far-field propagation estimates.
Under suitable local nonresonance conditions,
the Birkhoff normal form allows us to suppress
mass transport across spatial barriers over long
time scales. By constructing such barriers at
different spatial scales and combining the resulting
mass transport estimates with a far-field propagation
estimate, we obtain uniform bounds on the second
moment of the solution.

$\bullet$
The proofs for random and quasi-periodic potentials
follow the same strategy. In both cases, we prescribe
barrier centers at dyadic scales and establish local
nonresonance conditions simultaneously at these centers. The main difference lies in the measure estimates.
For random potentials, the local nonresonance estimate
follows from the independence of the site potentials,
whereas for quasi-periodic potentials, it follows from
the Nazarov--Tur\'an inequality. Once the common
nonresonant set is constructed, the remaining dynamical
estimates are deterministic and apply to both settings.

$\bullet$
We emphasize that the present work does not yet
provide a complete understanding of long-time
localization in the weakly nonlinear regime.
Indeed, our results are obtained by perturbing
around what is known in the physics literature
as the atomic limit, namely, by treating both
the hopping and nonlinear terms as perturbations
of the diagonal Hamiltonian.
A more challenging problem is to establish
long-time localization beyond the atomic limit,
where the hopping coefficient is fixed in a
regime in which the underlying linear operator
exhibits localization, and only the
nonlinear term is treated as a perturbation.
In this direction, Fishman--Krivolapov--Soffer
\cite{FKS08} established
dynamical localization for the nonlinear
Schr\"odinger equation on time scales of order
$\varepsilon_2^{-2}$.
More recently, De Roeck--Huveneers--Pro\'sniak
\cite{DHP25} established
the suppression of transport on super power-law
time scales beyond the atomic limit for
the disordered nonlinear Klein--Gordon chain.
Their approach, however, relies on specific
structural properties of the model and does not
directly extend to the nonlinear Schr\"odinger
equation.

$\bullet$
Another interesting problem is to extend our
results to higher-dimensional lattices.
In one dimension, the construction of spatial
barriers to suppress mass transport is relatively
straightforward from a geometric point of view.
In higher dimensions, however, the construction
of barriers separating an interior region from
the rest of the lattice becomes substantially
more involved and requires a finer understanding
of the geometry and combinatorial organization
of resonant and nonresonant regions.
We intend to investigate both the higher-dimensional
problem and long-time localization beyond the atomic
limit for nonlinear Schr\"odinger equations in
future work.

\subsection{Organization of our paper}

The remainder of the paper is organized as follows.
In Section 2, we develop a partial Birkhoff normal
form under suitable local nonresonance conditions
and establish the corresponding estimates on
mass transport across spatial barriers.
In Section 3, we establish the required probabilistic
estimates for random potentials and prove
Theorem~\ref{thm:random}.
In Section 4, we develop the nonresonance estimates
for quasi-periodic potentials, construct suitable
spatial barriers, and prove
Theorem~\ref{thm:quasiperiodic}.

\section{Local Birkhoff Normal Form}
\label{sec:normal-form}

In this section, we establish a partial Birkhoff normal
form for the discrete nonlinear Schr\"odinger equation
\eqref{eq} under a suitable local nonresonance
condition on the potential. The construction is
deterministic and does not depend on the particular
structure of the potential. It will be applied to
random and quasi-periodic potentials in the subsequent
sections.

Throughout this section, we assume that
$v=(v_j)_{j\in\mathbb Z}$ is a bounded real-valued
potential and set
\[
\varepsilon=|\varepsilon_1|+|\varepsilon_2|,
\qquad 0<\varepsilon<1.
\]

\subsection{Hamiltonian structure and preliminaries}
\label{subsec:nf-preliminaries}

Let $I_j=|q_j|^2$. The Hamiltonian associated with
\eqref{eq} is
\begin{equation}\label{eq:nf-Hamiltonian}
	\begin{aligned}
		H(q,\bar q)
		={}&\sum_{j\in\mathbb Z}v_j I_j
		+\frac{\varepsilon_2}{2}
		\sum_{j\in\mathbb Z}I_j^2+\varepsilon_1\sum_{j\in\mathbb Z}
		(q_j\bar q_{j+1}+\bar q_jq_{j+1}).
	\end{aligned}
\end{equation}
The equation can be written as
$$
\mathrm i\dot q_j=\frac{\partial H}{\partial\bar q_j}.
$$
For two Hamiltonians $G$ and $F$, with $F$
real-valued, let $X_F^t$ denote the Hamiltonian
flow generated by
$$
\dot q_j=-\mathrm i\frac{\partial F}{\partial\bar q_j}.
$$
We define the Poisson bracket by
\begin{equation}\label{eq:nf-Poisson}
	\{G,F\}
	=\mathrm i\sum_{j\in\mathbb Z}
	\left(
	\frac{\partial G}{\partial\bar q_j}
	\frac{\partial F}{\partial q_j}
	-
	\frac{\partial G}{\partial q_j}
	\frac{\partial F}{\partial\bar q_j}
	\right).
\end{equation}
Then
$$
\frac{d}{dt}(G\circ X_F^t)
=\{G,F\}\circ X_F^t.
$$

For a finitely supported multi-index
$\mathbf n=(n,n')$, where
$$
n=(n_j)_{j\in\mathbb Z},\qquad
n'=(n'_j)_{j\in\mathbb Z},
$$
and $n_j,n'_j\in\mathbb N$, we write
$$
q^n\bar q^{n'}
=\prod_{j\in\mathbb Z}q_j^{n_j}\bar q_j^{n'_j}.
$$
For $\mathbf n\ne0$, define
$$
\operatorname{supp}\mathbf n
=\{j\in\mathbb Z:n_j+n'_j\ne0\},
$$
$$
\Delta(\mathbf n)
=\operatorname{diam}(\operatorname{supp}\mathbf n)
=\max_{i,j\in\operatorname{supp}\mathbf n}|i-j|,
$$
and
$$
|\mathbf n|
=\sum_{j\in\mathbb Z}(n_j+n'_j).
$$

All monomials considered below have
$|\mathbf n|\ge2$ and satisfy
\begin{equation}\label{eq:nf-gauge}
	\sum_{j\in\mathbb Z}n_j
	=\sum_{j\in\mathbb Z}n'_j.
\end{equation}
Consequently, every Hamiltonian considered below
is gauge invariant and Poisson commutes with
the total mass
\[
\mathcal M=\sum_{j\in\mathbb Z}|q_j(t)|^2.
\]
In particular, its Hamiltonian flow preserves
the $\ell^2$-norm.

We define the set of resonant indices by
\begin{equation}\label{eq:nf-resonant}
	\mathcal N
	=\{\mathbf n:n_j=n'_j
	\text{ for every }j\in\mathbb Z\}.
\end{equation}
For $\mathbf n\in\mathcal N$, the corresponding
monomial depends only on the actions $I_j$.

\begin{definition}[Barrier sets]\label{def:barrier}
	For $a\ge0$ and $b>0$, define the symmetric barrier set
	\begin{equation}\label{eq:barrier-set}
		A(a,b):=\{j\in\mathbb Z~~\big|~~\big||j|-a\big|\le b\}.
	\end{equation}
\end{definition}

At each barrier, the normal form construction eliminates
nonresonant terms that transfer mass across $|j|=a$. This bounds the variation of $\mathcal{M}_{>a}$ in the transformed coordinates.

For a Hamiltonian
$$
G(q,\bar q)
=\sum_{\mathbf n}G(\mathbf n)q^n\bar q^{n'},
$$
we introduce the following weighted coefficient norm.

\begin{definition}[Weighted norm on the coefficients]	\label{def:nf-weighted-norm}
	For $r\ge1$, we define the weighted $\ell^1$ norm of the
	coefficients of the monomials in $G$ whose supports meet $A(a,N)$ by
	\begin{equation}\label{eq:norm}
		\left\|G\right\|_{a,N,r}
		:=\sum_{\supp\bm{n}\cap A(a,N)\ne\varnothing}
		|G(\bm{n})|\,|\bm{n}|\,r^{\Delta(\bm{n})+|\bm{n}|-1}.
	\end{equation}
\end{definition}

\begin{definition}[Support of a Hamiltonian]	\label{def:nf-support}
	Let
$$
	F(q,\bar q)=\sum_{\bm{m}}F(\bm{m})q^m\bar q^{m'}.
$$
	For $A\subset\mathbb Z$, we say that $F$ is supported in $A$ if every monomial with nonzero coefficient has its lattice support contained in $A$.
\end{definition}

We first recall the estimates for Poisson
brackets and Lie transformations.

\begin{lemma}\label{lem:bracket}
	Let $r>1$ and $0<\sigma\le r-1$. Let $F$ be a real-valued polynomial supported in $A(a,N)$, and let $G$ be analytic on $\left\|q\right\|_2<r$ with
	$\left\|G\right\|_{a,N,r}<\infty$. Then
	\begin{equation}\label{eq:poisson}
		\left\|\{G,F\}\right\|_{a,N,r-\sigma}
		\le \frac{1}{\sigma}\left\|G\right\|_{a,N,r}\left\|F\right\|_{a,N,r}.
	\end{equation}
	Define $G^{(0)}=G$ and $G^{(k)}=\{G^{(k-1)},F\}$ for $k\ge1$.
	Then
	\begin{equation}\label{eq:lie}
		\frac{1}{k!}\left\|G^{(k)}\right\|_{a,N,r-\sigma}
		\le
		\left(\frac{e\left\|F\right\|_{a,N,r}}{\sigma}\right)^k
		\left\|G\right\|_{a,N,r}.
	\end{equation}
	If $\frac{e}{\sigma}\left\|F\right\|_{a,N,r}\le\frac{1}{2}$, the time-one map $X_F^1$ satisfies
	\begin{equation}\label{eq:pullback}
		\left\|G\circ X_F^1\right\|_{a,N,r-\sigma}\le2\left\|G\right\|_{a,N,r},
	\end{equation}
	where $G\circ X_F^1=\sum_{k\ge0}\frac{1}{k!}G^{(k)}$ on $\left\|q\right\|_2<r-\sigma$.
\end{lemma}

\begin{proof}
	By \eqref{eq:nf-Poisson},
	\begin{equation*}
		\{G,F\}=\sum_{\bm{l}}\{G,F\}(\bm{l})q^l\bar q^{l'},
	\end{equation*}
	with
	\begin{align*}
		\{G,F\}(\bm{l})
		&=\mathrm i\sum_{j\in\mathbb Z}
		\sum_{\bm{n}+\bm{m}=\bm{l}+(e_j,e_j)}
		(n'_jm_j-n_jm'_j)G(\bm{n})F(\bm{m}),
	\end{align*}
	where $e_j$ is the sequence equal to one at $j$ and zero elsewhere.
	A nonzero summand requires $j\in\supp\bm{n}\cap\supp\bm{m}$, hence
$$
	\begin{aligned}
		&\supp\bm{n}\cap A(a,N)\ne\varnothing,
		&\qquad&|\bm{l}|=|\bm{n}|+|\bm{m}|-2,\\
		&\supp\bm{m}\subset A(a,N),
		&\qquad&\Delta(\bm{l})\le\Delta(\bm{n})+\Delta(\bm{m}).
	\end{aligned}
$$
	The binomial formula gives
$$
	r^{|\bm{l}|}=((r-\sigma)+\sigma)^{|\bm{l}|}
	\ge|\bm{l}|\sigma(r-\sigma)^{|\bm{l}|-1}.
$$
	Therefore, since $1\le r-\sigma<r$,
$$
	\begin{aligned}
		|\bm{l}|(r-\sigma)^{\Delta(\bm{l})+|\bm{l}|-1}
		&\le|\bm{l}|(r-\sigma)^{\Delta(\bm{n})+\Delta(\bm{m})+|\bm{l}|-1}\\
		&\le\frac{1}{\sigma}r^{\Delta(\bm{n})+\Delta(\bm{m})+|\bm{l}|}\nonumber\\
		&=\frac{1}{\sigma}
		r^{\Delta(\bm{n})+|\bm{n}|-1}r^{\Delta(\bm{m})+|\bm{m}|-1}.
	\end{aligned}
$$
	Each contributing triple $(\bm{n},\bm{m},j)$ determines a unique output
	$\bm{l}=\bm{n}+\bm{m}-(e_j,e_j)$. Reordering the nonnegative sums gives
	\begin{align*}
		\left\|\{G,F\}\right\|_{a,N,r-\sigma}
		&=\sum_{\supp\bm{l}\cap A(a,N)\ne\varnothing}
		|\{G,F\}(\bm{l})|\,|\bm{l}|\,(r-\sigma)^{\Delta(\bm{l})+|\bm{l}|-1}\\
		&\le\sum_{\supp\bm{l}\cap A(a,N)\ne\varnothing}\sum_{j\in\mathbb Z}
		\sum_{\bm{n}+\bm{m}=\bm{l}+(e_j,e_j)}
		|G(\bm{n})F(\bm{m})|\,|n'_jm_j-n_jm'_j|\\
		&\qquad\cdot |\bm{l}|(r-\sigma)^{\Delta(\bm{l})+|\bm{l}|-1}\\
		&\le\frac{1}{\sigma}
		\sum_{\substack{\supp\bm{n}\cap A(a,N)\ne\varnothing\\
				\supp\bm{m}\subset A(a,N)}}
		|G(\bm{n})F(\bm{m})|\sum_{j\in\mathbb Z}|n'_jm_j-n_jm'_j|\\
		&\qquad\cdot r^{\Delta(\bm{n})+|\bm{n}|-1}r^{\Delta(\bm{m})+|\bm{m}|-1}\\
		&\leq \frac{1}{\sigma}
		\sum_{\substack{\supp\bm{n}\cap A(a,N)\ne\varnothing\\
				\supp\bm{m}\subset A(a,N)}}
		|G(\bm{n})F(\bm{m})|\,|\bm{n}|\,|\bm{m}|\\
		&\qquad\cdot r^{\Delta(\bm{n})+|\bm{n}|-1}r^{\Delta(\bm{m})+|\bm{m}|-1}\\
		&\leq\frac{1}{\sigma}\left\|G\right\|_{a,N,r}
		\left\|F\right\|_{a,N,r},
	\end{align*}
	which proves \eqref{eq:poisson}. Applying this estimate $k$ times with
	radius loss $\frac{\sigma}{k}$ gives
	\begin{align*}
		\left\|G^{(k)}\right\|_{a,N,r-\sigma}
		&\le\frac{k}{\sigma}\left\|F\right\|_{a,N,r}
		\left\|G^{(k-1)}\right\|_{a,N,r-\frac{(k-1)\sigma}{k}}\\
		&\le\cdots\le
		\left(\frac{k\left\|F\right\|_{a,N,r}}{\sigma}\right)^k
		\left\|G\right\|_{a,N,r},
	\end{align*}
	Dividing by $k!$ gives
	\begin{align*}
		\frac{1}{k!}\left\|G^{(k)}\right\|_{a,N,r-\sigma}
		&\le\frac{k^k}{k!}
		\left(\frac{\left\|F\right\|_{a,N,r}}{\sigma}\right)^k
		\left\|G\right\|_{a,N,r}\\
		&\le\left(\frac{e\left\|F\right\|_{a,N,r}}{\sigma}\right)^k
		\left\|G\right\|_{a,N,r}.
	\end{align*}
	By the gauge invariance noted above, $\{\mathcal M,F\}=0$, and hence
$$
	\|X_F^t q\|_2=\|q\|_2.
$$
	Thus, for $\|q\|_2<r-\sigma$, the trajectory $X_F^t (q)$ remains in
	$\{\|q\|_2<r\}$ for $0\le t\le1$. Therefore,
	Taylor's formula along the flow of $F,$ together with \eqref{eq:lie}
	gives the Lie expansion on $\left\|q\right\|_2<r-\sigma$. Hence
	\begin{align*}
		\left\|G\circ X_F^1\right\|_{a,N,r-\sigma}
		&\le\sum_{k\ge0}\frac{1}{k!}
		\left\|G^{(k)}\right\|_{a,N,r-\sigma}\\
		&\le\sum_{k\ge0}
		\left(\frac{e\left\|F\right\|_{a,N,r}}{\sigma}\right)^k
		\left\|G\right\|_{a,N,r}
		\le2\left\|G\right\|_{a,N,r},
	\end{align*}
	which proves \eqref{eq:pullback}.
\end{proof}

\subsection{Local nonresonance and the normal form theorem}
\label{subsec:nf-theorem}

For a finitely supported multi-index $\mathbf n$,
we define the frequency divisor
\begin{equation}\label{eq:nf-divisor}
	\Omega_v(\mathbf n)
	=\sum_{j\in\mathbb Z}(n_j-n'_j)v_j.
\end{equation}

We introduce the local nonresonance condition
needed for the normal form construction.

\begin{definition}[Nonresonance condition]	\label{def:nf-nonresonance}
	Fix $0<\varepsilon<1$, $0<\alpha<\frac{1}{2}$, an integer $M\ge4$,
	and $N=M^2$. 	For each integer $a\ge0$, let
	$\Omega_a$ denote the set of bounded
	real-valued potentials satisfying
	\begin{equation}\label{eq:nonres}
		\left|\sum_{j\in\mathbb Z}(n_j-n'_j)v_j\right|\ge\varepsilon^\alpha
	\end{equation}
	for every multi-index $\bm{n}$ with
	\[
	\bm{n}\notin\mathcal N,\qquad
	\supp\bm{n}\cap A\!\left(a,\frac{N}{2}\right)\ne\varnothing,\qquad
	\Delta(\bm{n})\le M,\qquad 2\le|\bm{n}|\le2M+2.
	\]We refer to \(v\in\Omega_a\) as nonresonant at the barrier centered at \(\pm a\).
\end{definition}

We take $\varepsilon=|\varepsilon_1|+|\varepsilon_2|$ sufficiently small.
Write the Hamiltonian in \eqref{eq:nf-Hamiltonian} as
$$
H_1=D+P_1,\qquad
D=\sum_{j\in\mathbb Z} v_jI_j,\qquad P_1=Z_1+R_1,
$$
where
$$
Z_1=\frac{\varepsilon_2}{2}\sum_{j\in\mathbb Z} I_j^2,\qquad
R_1=\varepsilon_1\sum_{j\in\mathbb Z}
(q_j\bar q_{j+1}+\bar q_jq_{j+1}).
$$
Throughout this section, parameter degree means total degree in $(\varepsilon_1,\varepsilon_2)$ with $a,M,N$ and $v$ held fixed. The second index of $P_{1,\ell}$ records its parameter degree. Since $Z_1$ and $R_1$ are linear in $\varepsilon_2$ and $\varepsilon_1$, respectively, we have
$$
P_{1,1}=Z_1+R_1,\qquad P_{1,\ell}=0\quad(\ell\ge2).
$$
The following theorem is the main
deterministic result of this section.

\begin{theorem}[Local Birkhoff normal form]
	\label{thm:local-BNF}
	Fix $0<\alpha<1/2$. Let
$$
	\varepsilon=|\varepsilon_1|+|\varepsilon_2|
$$
	be sufficiently small. Choose an integer
	$M\ge4$ and set $N=M^2$. Assume that
	\begin{equation}\label{eq:nf-smallness}
		8eC_0NM^2\varepsilon^{1/2-\alpha}
		\le1,
		\qquad C_0=1024.
	\end{equation}
	
	For every integer $a\ge0$ and every
	$v\in\Omega_a$, there exist real-valued,
	gauge-invariant polynomials
	$F_1,\ldots,F_M$ with the following properties:
	
	\begin{itemize}
		\item [(I)] Each $F_s$ is homogeneous of degree $s$
		in $(\varepsilon_1,\varepsilon_2)$ and
		supported in $A(a,N/2+s)$.
		\item[(II)] 	Let
		\[
		\Gamma_s=X_{F_s}^1,
		\qquad
		\Gamma=\Gamma_1\circ\cdots\circ\Gamma_M.		\]
		Then $\Gamma$ is symplectic and preserves
		the total mass. Moreover,
		\begin{equation}\label{eq:nf-identity}
			(\Gamma q)_j=q_j,
			\qquad
			j\notin A(a,N/2+M).
		\end{equation}		
		For $\|q\|_2<3$, one has
		\begin{equation}\label{eq:nf-near-identity}
			\|\Gamma q-q\|_2
			\le CN\varepsilon^{1-\alpha}.
		\end{equation}
		\item[(III)]	The transformed Hamiltonian takes the form
		\begin{equation}\label{eq:nf-normal-form}
			H\circ\Gamma
			=D+\sum_{\ell\ge1}P_{M+1,\ell},
		\end{equation}
		where
		\[
		D=\sum_{j\in\mathbb Z}v_jI_j, ~~~~~	
		P_{M+1,\ell}
		=\sum_{\mathbf n}
		P_{M+1,\ell}(\mathbf n)q^n\bar q^{n'}.
		\]
		Each $P_{M+1,\ell}$ is real-valued,
		gauge invariant, and homogeneous of
		degree $\ell$ in $(\varepsilon_1,\varepsilon_2)$.
			If $P_{M+1,\ell}(\mathbf n)\ne0$, then
		\begin{equation}\label{eq:nf-degree-diameter}
			|\mathbf n|\ge2,
			\qquad
			\Delta(\mathbf n)+\frac{|\mathbf n|-2}{2}
			\le\ell.
		\end{equation}
		
		For $1\le\ell\le M$, one has
		\begin{equation}\label{eq:nf-elimination}
			P_{M+1,\ell}(\mathbf n)=0\qquad	\mbox{if~~}	
		\mathbf n\notin\mathcal N
		 \mbox{~~and~~}	
		\operatorname{supp}\mathbf n
		\cap A(a,N/2)\ne\varnothing.
			\end{equation}	
		Every monomial of $H\circ\Gamma-H$
		is supported in $A(a,N/2+M+1)$.
		
		\item[(IV)]The terms of parameter degree $M+1$
		and higher satisfy
		\begin{equation}\label{eq:nf-remainder}
			\sum_{\ell\ge M+1}
			\|P_{M+1,\ell}\|_{a,N,3}
			\le CN\varepsilon^{(M+2)/2},
		\end{equation}
		where $C>0$ is an absolute constant.
		
		Moreover,
		\begin{equation}\label{eq:nf-mass-commutation}
			\{\mathcal M_{>a},P_{M+1,\ell}\}=0,
			\qquad 1\le\ell\le M.
		\end{equation}
	\end{itemize}

\end{theorem}

	

\subsection{The iteration lemma}
\label{subsec:nf-iteration}

We prove Theorem~\ref{thm:local-BNF}
by constructing $M$ local symplectic
transformations.

Set
\begin{equation}\label{eq:radii-iteration}
	\begin{aligned}
		&r_1=4,\qquad \sigma=\frac{1}{M},\qquad C_0=1024,\\
		&r_s=4-\sigma(s-1)\quad(1\le s\le M+1),\\
		&r_{s+1}=r_s-\sigma,\qquad r_{M+1}=3.
	\end{aligned}
\end{equation}

At step $s$, we write
\begin{equation}\label{eq:nf-Hs}
	H_s=D+P_s,
	\qquad
	P_s=\sum_{\ell\ge1}P_{s,\ell},  \qquad  P_{s,\ell}
	=\sum_{\mathbf n}
	P_{s,\ell}(\mathbf n)q^n\bar q^{n'}
\end{equation}
where $ P_{s,\ell}$ is homogeneous of degree $\ell$ in
$(\varepsilon_1,\varepsilon_2)$.


We remove the nonresonant monomials
of $P_{s,s}$ whose supports meet
$A(a,N/2)$. Their sum is
\begin{equation}\label{eq:nf-Rs}
	\widetilde {\mathcal{R}}_s
	=
	\sum_{\substack{
			\mathbf n\notin\mathcal N\\
			\operatorname{supp}\mathbf n
			\cap A(a,N/2)\ne\varnothing}}
	P_{s,s}(\mathbf n)q^n\bar q^{n'}.
\end{equation}

We seek a generating Hamiltonian $F_s$
satisfying the homological equation
\begin{equation}\label{eq:nf-homological}
	\{D,F_s\}=-	\widetilde {\mathcal{R}}_s.
\end{equation}
Its time-one map
$
\Gamma_s=X_{F_s}^1
$
defines the new Hamiltonian
$
H_{s+1}=H_s\circ\Gamma_s.
$

\begin{lemma}[Normal form iteration]
	\label{lem:nf-iteration}
	Fix $1\le s\le M$ and $v\in\Omega_a$. Suppose that $H_s$ is analytic
	on $\left\|q\right\|_2<r_s$ and has the form
	\eqref{eq:nf-Hs}, with each $P_{s,\ell}$ real-valued.
	Assume that every monomial of $H_s-H_1$ is supported in
	$A(a,\frac{N}{2}+M+1)$. Suppose further that
	\begin{align}
		&P_{s,\ell}(\bm{n})\ne0
		\quad\Longrightarrow\quad
		|\bm{n}|\ge2,\quad \Delta(\bm{n})+\frac{|\bm{n}|-2}{2}\le\ell,
		\qquad \ell\ge1,
		\label{eq:order-support}\\
		&P_{s,\ell}(\bm{n})=0
		\quad\text{if } \ \ 1\le\ell<s,\ \bm{n}\notin\mathcal N
		\text{ and } \supp\bm{n}\cap A(a,\frac{N}{2})\ne\varnothing,
		\label{eq:low-order-zero}\\
		&\sum_{h\ge\ell}\left\|P_{s,h}\right\|_{a,N,r_s}
		\le C_0N\left(1+\frac{s-1}{M}\right)
		\varepsilon^{\frac{\ell+1}{2}},
		\qquad 1\le\ell\le M+1.
		\label{eq:tail-induction}
	\end{align}
	Then \eqref{eq:nf-homological} has a real-valued polynomial
	solution $F_s$, homogeneous of degree $s$ in
	$(\varepsilon_1,\varepsilon_2)$ and supported in
	$A(a,\frac{N}{2}+s)$. Its time-one map $\Gamma_s=X_{F_s}^1$
	is symplectic, preserves mass and satisfies
	\begin{equation}\label{eq:step-nearid}
		\left\|\Gamma_s q-q\right\|_2
		\le 2C_0N\varepsilon^{\frac{s+1}{2}-\alpha},
		\qquad \left\|q\right\|_2<r_{s+1}.
	\end{equation}
	The transformed Hamiltonian $H_{s+1}=H_s\circ\Gamma_s$ is analytic
	on $\left\|q\right\|_2<r_{s+1}$ and satisfies the same hypotheses (\ref{eq:order-support})-(\ref{eq:tail-induction})
	with $s$ replaced by $s+1$.
\end{lemma}

\begin{proof}
	\emph{Step 1. Solution of the homological equation.}
	The homological equation \eqref{eq:nf-homological} has the solution
	\begin{equation}\label{eq:generator}
		F_s=\mathrm i
		\sum_{\substack{
				\bm{n}\notin\mathcal N,\ \supp\bm{n}\cap A(a,\frac{N}{2})\ne\varnothing\\
				|\bm{n}|\ge2,\ \Delta(\bm{n})+\frac{|\bm{n}|-2}{2}\le s}}
		\frac{P_{s,s}(\bm{n})}{\sum_{j\in\mathbb Z}(n_j-n'_j)v_j}\,q^n\bar q^{n'}.
	\end{equation}
	Since $\Delta(\bm{n})\le s$ and
	$|\bm{n}|\le2s+2$, each denominator has the lower bound in \eqref{eq:nonres}.
	For $i\in\supp\bm{n}\cap A(a,\frac{N}{2})$ and $j\in\supp\bm{n}$,
$$
	\big||j|-a\big|
	\le |j-i|+\big||i|-a\big|
	\le s+\frac{N}{2}.
$$
	Thus $F_s$ is a real-valued polynomial supported in $A(a,\frac{N}{2}+s)$.
	By \eqref{eq:generator}, \eqref{eq:nonres} and \eqref{eq:tail-induction},
	\begin{equation*}
		\left\|\widetilde{\mathcal R}_s\right\|_{a,N,r_s}
		\le \left\|P_{s,s}\right\|_{a,N,r_s}
		\le 2C_0N\varepsilon^{\frac{s+1}{2}},
	\end{equation*}
	and hence
	\begin{equation}\label{eq:generator-bound}
		\left\|F_s\right\|_{a,N,r_s}
		\le \varepsilon^{-\alpha}
		\left\|\widetilde{\mathcal R}_s\right\|_{a,N,r_s}
		\le 2C_0N\varepsilon^{\frac{s+1}{2}-\alpha}.
	\end{equation}
	
	\smallskip
	\noindent\emph{Step 2. Estimate for the time-one map.}
	The flow of $F_s$ is symplectic and preserves mass. For
	$\left\|q\right\|_2<r_{s+1}$, we have
	\begin{align}\label{eq:xlc}
		\left(\sum_{j\in\mathbb Z}
		\left|\frac{\partial F_s}{\partial\bar q_j}(q)\right|^2
		\right)^{\frac{1}{2}}
		&\le \sum_{j\in\mathbb Z}\left|\frac{\partial F_s}{\partial\bar q_j}(q)\right|\nonumber\\
		&\le \sum_{\bm{n}} |F_s(\bm{n})|\,|\bm{n}|\,r_{s+1}^{|\bm{n}|-1}\nonumber\\
		&\le \left\|F_s\right\|_{a,N,r_s},
	\end{align}
	since $1\le r_{s+1}<r_s$ and $A(a,\frac{N}{2}+s)\subset A(a,N)$. Moreover, 
	the trajectory starting from
	$\|q\|_2<r_{s+1}$ remains in this ball by using  the conservation of  $\ell^2$-mass.  Hence,
	integrating \eqref{eq:xlc} along the flow and using \eqref{eq:generator-bound} gives
	$$
	\left\|\Gamma_s q-q\right\|_2
	\le \left\|F_s\right\|_{a,N,r_s}
	\le 2C_0N\varepsilon^{\frac{s+1}{2}-\alpha},
$$
	which proves \eqref{eq:step-nearid}.
	
	\smallskip
	\noindent\emph{Step 3. Transformation of the Hamiltonian.}
	By \eqref{eq:generator-bound} and \eqref{eq:nf-smallness},
	\begin{equation}\label{eq:step-lie-factor}
		\frac{e}{\sigma}\left\|F_s\right\|_{a,N,r_s}
		\le \varepsilon^{\frac{s}{2}}
		\left(2e C_0NM\varepsilon^{\frac{1}{2}-\alpha}\right)
		\le \frac{\varepsilon^{\frac{s}{2}}}{4M}<\frac{1}{2} .
	\end{equation}
	We may therefore apply Lemma~\ref{lem:bracket} on
	$\left\|q\right\|_2<r_{s+1}$. Write $G^{(0)}=G$ and
	$G^{(k+1)}=\{G^{(k)},F_s\}$. By the homological equation \eqref{eq:nf-homological},
	$D^{(k+1)}=-\widetilde{\mathcal R}_s^{(k)}$, so
	\[
	\begin{aligned}
		H_{s+1}
		&=H_s\circ\Gamma_s
		=D+P_s+\sum_{k\ge1}\frac{D^{(k)}+P_s^{(k)}}{k!}\\
		&=D+P_s-\widetilde{\mathcal R}_s
		+\sum_{k\ge1}\frac{1}{k!}
		\left(P_s-\frac{\widetilde{\mathcal R}_s}{k+1}\right)^{(k)}.
	\end{aligned}
	\]
	Each bracket with $F_s$ increases the degree in
	$(\varepsilon_1,\varepsilon_2)$ by $s$. Collecting the terms of
	degree $\ell$ gives
	\begin{equation}\label{eq:recursion}
		\begin{aligned}
			P_{s+1,\ell}
			&=P_{s,\ell}-\mathbf 1_{\{\ell=s\}}\widetilde{\mathcal R}_s\\
			&\quad+
			\sum_{\substack{h,k\ge1\\h+ks=\ell}}\frac{1}{k!}
			\left(P_{s,h}
			-\frac{\mathbf 1_{\{h=s\}}}{k+1}
			\widetilde{\mathcal R}_s\right)^{(k)}.
		\end{aligned}
	\end{equation}
	Since $h+ks\ge s+1$ in the last sum,
	$$
	P_{s+1,\ell}=P_{s,\ell}\quad(1\le\ell<s),\qquad
	P_{s+1,s}=P_{s,s}-\widetilde{\mathcal R}_s.
$$
	At degree
	$s$, the coefficient of every nonresonant monomial whose support
	meets $A(a,\frac{N}{2})$ vanishes by the definition of
	$\widetilde{\mathcal R}_s$. This proves \eqref{eq:low-order-zero}
	at step $s+1$.
	
	\smallskip
	\noindent\emph{Step 4. Degree, diameter and support of the new monomials.}
	We prove by induction on $k$ that
	\[
	P_{s,h}^{(k)}(\bm{l})\ne0
	\quad\Longrightarrow\quad
	|\bm{l}|\ge2,\qquad \Delta(\bm{l})+\frac{|\bm{l}|-2}{2}\le h+ks.
	\]
	For $k=0$, this is \eqref{eq:order-support}. For $k\ge1$, consider
	a nonzero term in $P_{s,h}^{(k)}=\{P_{s,h}^{(k-1)},F_s\}$
	arising from monomials with indices $\bm{n}$ and $\bm{m}$, respectively.
	Its index $\bm{l}$ satisfies
$$
	|\bm{l}|=|\bm{n}|+|\bm{m}|-2\ge2,\qquad \Delta(\bm{l})\le\Delta(\bm{n})+\Delta(\bm{m}),
$$
	so
	$$
	\begin{aligned}
		\Delta(\bm{l})+\frac{|\bm{l}|-2}{2}
		&\le \left(\Delta(\bm{n})+\frac{|\bm{n}|-2}{2}\right)
		+\left(\Delta(\bm{m})+\frac{|\bm{m}|-2}{2}\right)\\
		&\le \bigl(h+(k-1)s\bigr)+s
		=h+ks.
	\end{aligned}
$$
	Collecting the terms with $h+ks=\ell$ in \eqref{eq:recursion} gives
	\[
	P_{s+1,\ell}(\bm{l})\ne0
	\quad\Longrightarrow\quad
	|\bm{l}|\ge2,\qquad \Delta(\bm{l})+\frac{|\bm{l}|-2}{2}\le\ell,
	\]
	which proves \eqref{eq:order-support} at step $s+1$.
	Since $H_1$ contains only on-site and nearest-neighbour terms,
	$\{H_1,F_s\}$ is supported in $A(a,\frac{N}{2}+s+1)$.
	Moreover, \(F_s\) is also supported in \(A(a,N/2+M+1)\). Hence every nonzero Poisson bracket between a monomial of \(H_s-H_1\) and \(F_s\) remains supported in this set. The Lie expansion therefore preserves the support condition on $H_s-H_1$.
	
	\smallskip
	\noindent\emph{Step 5. Estimate of the new remainder.}
	We prove \eqref{eq:tail-induction} at step $s+1$ for
	$1\le\ell\le M+1$. By \eqref{eq:lie} and \eqref{eq:step-lie-factor},
	\begin{equation}\label{eq:step-iterated-bracket}
		\frac{1}{k!}\left\|G^{(k)}\right\|_{a,N,r_{s+1}}
		\le \left(\frac{e}{\sigma}\left\|F_s\right\|_{a,N,r_s}\right)^k
		\left\|G\right\|_{a,N,r_s}
		\le \frac{\varepsilon^{\frac{ks}{2}}}{(4M)^k}
		\left\|G\right\|_{a,N,r_s},\quad k\ge1.
	\end{equation}
	Using \eqref{eq:recursion}, \eqref{eq:step-iterated-bracket} and
	$h+ks\ge\ell$, we obtain
	\begin{align}\label{eq:ps}
		\sum_{h\ge\ell}\left\|P_{s+1,h}\right\|_{a,N,r_{s+1}}
		\le \sum_{h\ge\ell}\left\|P_{s,h}\right\|_{a,N,r_s}+
		\sum_{k\ge1}\frac{\varepsilon^{\frac{ks}{2}}}{(4M)^k}
		\sum_{\substack{h\ge1\\h+ks\ge\ell}}
		\left\|P_{s,h}\right\|_{a,N,r_s}.
	\end{align}
	By \eqref{eq:tail-induction},
	\begin{align}\label{eq:ps1}
		\varepsilon^{\frac{ks}{2}}
		\sum_{\substack{h\ge1\\h+ks\ge\ell}}
		\left\|P_{s,h}\right\|_{a,N,r_s}
		&\le 2C_0N
		\begin{cases}
			\varepsilon^{\frac{ks}{2}}\varepsilon^{\frac{\ell-ks+1}{2}},
			&ks<\ell,\\[2pt]
			\varepsilon^{\frac{ks}{2}}\varepsilon, &ks\ge\ell
		\end{cases}\nonumber\\
		&\le 2C_0N\varepsilon^{\frac{\ell+1}{2}}.
	\end{align}
	Substituting \eqref{eq:ps1} into \eqref{eq:ps} gives
	\begin{equation}\label{eq:step-tail}
		\begin{aligned}
			\sum_{h\ge\ell}\left\|P_{s+1,h}\right\|_{a,N,r_{s+1}}
			&\le \sum_{h\ge\ell}\left\|P_{s,h}\right\|_{a,N,r_s}
			+\sum_{k\ge1}\frac{\varepsilon^{\frac{ks}{2}}}{(4M)^k}
			\sum_{\substack{h\ge1\\h+ks\ge\ell}}
			\left\|P_{s,h}\right\|_{a,N,r_s}\\
			&\le C_0N\varepsilon^{\frac{\ell+1}{2}}
			\left(1+\frac{s-1}{M}
			+2\sum_{k\ge1}\frac{1}{(4M)^k}\right)\\
			&= C_0N\varepsilon^{\frac{\ell+1}{2}}
			\left(1+\frac{s-1}{M}+\frac{2}{4M-1}\right)\\
			&\le C_0N\left(1+\frac{s}{M}\right)
			\varepsilon^{\frac{\ell+1}{2}}.
		\end{aligned}
	\end{equation}

	This proves \eqref{eq:tail-induction}
	at step $s+1$ and completes the proof.
\end{proof}

\subsection{Proof of the normal form theorem}
\label{subsec:nf-proof}

\begin{proof}[Proof of
	Theorem~\ref{thm:local-BNF}]

	\emph{Step 1. The initial Hamiltonian.}
By \eqref{eq:nf-Hamiltonian}, $H_1=D+P_{1,1}$, where
$$
P_{1,1}
=\varepsilon_1\sum_{j\in\mathbb Z}
(q_j\bar q_{j+1}+\bar q_jq_{j+1})
+\frac{\varepsilon_2}{2}\sum_{j\in\mathbb Z} I_j^2,
\qquad P_{1,h}=0\quad(h\ge2).
$$
By \eqref{eq:norm}, with $A=A(a,N)$,
$$
\begin{aligned}
	\left\|P_{1,1}\right\|_{a,N,4}
	&=\sum_{\supp\bm{n}\cap A\ne\varnothing}
	|P_{1,1}(\bm{n})|\,|\bm{n}|\,4^{\Delta(\bm{n})+|\bm{n}|-1}\\
	&=2|\varepsilon_1|\cdot 2\cdot 4^{1+2-1}
	\sum_{\substack{j\in\mathbb Z\\\{j,j+1\}\cap A\ne\varnothing}}1
	+\frac{|\varepsilon_2|}{2}\cdot 4\cdot 4^{0+4-1}
	\sum_{j\in A}1\\
	&\le 64|\varepsilon_1|
	\sum_{j\in\mathbb Z}\bigl(\mathbf 1_A(j)+\mathbf 1_A(j+1)\bigr)
	+128|\varepsilon_2|\,\#A\\
	&=128(|\varepsilon_1|+|\varepsilon_2|)\,\#A\\
	&\le 128\varepsilon\cdot 2(2N+1)
	\le C_0N\varepsilon.
\end{aligned}
$$
Here $\#A\le2(2N+1)$ follows from
$A=\bigl([-a-N,-a+N]\cup[a-N,a+N]\bigr)\cap\mathbb Z$.
Since $P_{1,h}=0$ for $h\ge2$, this proves
\eqref{eq:tail-induction} at $s=1$.
	
	\medskip
	\noindent
\emph{Step 2. Composition of the transformations.}
	
	Applying Lemma~\ref{lem:nf-iteration}
	successively for $s=1,\ldots,M$,
	we obtain
$$
	\Gamma=\Gamma_1\circ\cdots\circ\Gamma_M
$$
	and
$$
	H\circ\Gamma
	=H_{M+1}
	=D+\sum_{\ell\ge1}P_{M+1,\ell}.
	$$
	
	Each $\Gamma_s$ is symplectic and
	preserves mass. Therefore the composition
	$\Gamma$ is also symplectic and
	mass preserving.
	
	Since $F_s$ is supported in
	$A(a,N/2+s)$, its Hamiltonian flow
	fixes every coordinate outside this set.
	
	Consequently,
$$
	(\Gamma q)_j=q_j,
	\qquad
	j\notin A(a,N/2+M),
$$
	which proves \eqref{eq:nf-identity}.
	
	By \eqref{eq:step-nearid},
\begin{align*}
	\left\|\Gamma q-q\right\|_2
	&\le \sum_{s=1}^M
	\sup_{\left\|p\right\|_2<3}\left\|\Gamma_s p-p\right\|_2\le 2C_0N\varepsilon^{1-\alpha}
	\sum_{s=1}^M\varepsilon^{\frac{s-1}{2}}\nonumber\\
	&\le \frac{2C_0N\varepsilon^{1-\alpha}}{1-\sqrt{\varepsilon}}
	\le CN\varepsilon^{1-\alpha}.
\end{align*}
	Here all intermediate transformations
	remain in the required analytic domains
	because they preserve the $\ell^2$-norm.	
	This proves \eqref{eq:nf-near-identity}.
	
	\medskip
	\noindent
	\emph{Step 3. The normal form and the remainder.}
	
	At $s=M+1$, the iteration gives
$$
	P_{M+1,\ell}(\mathbf n)=0,
	\qquad1\le\ell\le M,
	$$
	whenever
$$
	\mathbf n\notin\mathcal N,
	\qquad
	\operatorname{supp}\mathbf n
	\cap A(a,N/2)\ne\varnothing.
$$
	This proves \eqref{eq:nf-elimination}.
	
	The degree-diameter estimate
	\eqref{eq:nf-degree-diameter}
	and the support property follow
	from Lemma~\ref{lem:nf-iteration}.
	
	Taking $\ell=M+1$ in the final
	induction estimate and using
	$r_{M+1}=3$, we obtain
$$\sum_{h\ge M+1}
		\|P_{M+1,h}\|_{a,N,3}
		\le
		C_0N\left(1+\frac MM\right)
		\varepsilon^{(M+2)/2}=2C_0N\varepsilon^{(M+2)/2}.
$$
	Thus
	\[
	\sum_{h\ge M+1}
	\|P_{M+1,h}\|_{a,N,3}
	\le CN\varepsilon^{(M+2)/2},
	\]
	which proves \eqref{eq:nf-remainder}.
	
	\medskip
	\noindent
		\noindent\emph{Step 4. Commutation with the mass outside radius $a$.}
	Fix $1\le\ell\le M$. Since $\sum_{j\in\mathbb Z}(n_j-n'_j)=0$ for every
	monomial of $P_{M+1,\ell}$, a nonzero contribution would give
	\[
	\begin{aligned}
		P_{M+1,\ell}(\bm{n})\sum_{\substack{j\in\mathbb Z\\|j|>a}}(n_j-n'_j)\ne0
		&\ \Longrightarrow\
		\bm{n}\notin\mathcal N,\quad
		|i|\le a<|j|\ \text{for some }i,j\in\supp\bm{n}\\
		&\ \Longrightarrow\
		0<|j|-a\le |j-i|\le\Delta(\bm{n})\le\ell\le M\le\frac{N}{2}\\
		&\ \Longrightarrow\
		j\in\supp\bm{n}\cap A(a,\frac{N}{2})\\
		&\ \overset{\eqref{eq:nf-elimination}}{\Longrightarrow}\
		P_{M+1,\ell}(\bm{n})=0,
	\end{aligned}
	\]
	a contradiction. Therefore, by \eqref{eq:nf-Poisson},
	\begin{equation*}
		\left\{\mathcal{M}_{>a},P_{M+1,\ell}\right\}
		=\mathrm i\sum_{\bm{n}}
		\left(\sum_{\substack{j\in\mathbb Z\\|j|>a}}(n_j-n'_j)\right)
		P_{M+1,\ell}(\bm{n})\,q^n\bar q^{n'}
		=0.
	\end{equation*}
	
	This completes the proof of
	Theorem~\ref{thm:local-BNF}.
\end{proof}

\section{Long-Time localization for Random Potentials}
\label{sec:random-stability}

In this section, we prove Theorem~\ref{thm:random}
by combining the deterministic local Birkhoff
normal form established in
Section~\ref{sec:normal-form} with probabilistic
nonresonance estimates and a multiscale
decomposition of the lattice.

Throughout this section, we assume that
$(v_j)_{j\in\mathbb Z}$ are independent
random variables uniformly distributed
on $[0,1]$, and that
$$
\varepsilon_1,\varepsilon_2>0,
\qquad
\varepsilon=\varepsilon_1+\varepsilon_2.
$$
We fix
$$
0<\alpha<\frac1{100}.
$$

Let
\begin{equation}\label{eq:rand-MN}
	M=
	\left\lceil
	\frac{|\ln\varepsilon|}
	{200\ln|\ln\varepsilon|}
	\right\rceil, \qquad  N=M^2
\end{equation}
be the number of normal form steps chosen in Theorem \ref{thm:local-BNF}. Thus
\begin{equation}\label{Mparams}
\frac{|\ln\varepsilon|}
{200\ln|\ln\varepsilon|}\leq M <\frac{|\ln\varepsilon|}
{200\ln|\ln\varepsilon|}+1.
\end{equation}
 Define 
\begin{equation}\label{eq:rand-time}
	T_\varepsilon
	=
	\exp\left(
	\frac{|\ln\varepsilon|^2}
	{6000\ln|\ln\varepsilon|}
	\right).
\end{equation}

We always take $\varepsilon$ sufficiently small
so that $M\ge4$ and the smallness condition
\eqref{eq:nf-smallness} holds.


\subsection{Strategy of the proof}\label{subsec:strategy}

 Define
	\begin{equation}\label{eq:radii}
		\begin{gathered}
			R_0=4N,\qquad R_k=2^k\cdot R_0,\qquad a_k=R_k-N,
			\qquad k\ge0,\\
			K=\min\{k\in\mathbb Z_{\ge0}:
			R_k\ge16\cdot\varepsilon_1T_\varepsilon\}.
		\end{gathered}
	\end{equation}
	For each $0\le k<K$, the barrier consists of the two intervals
	\begin{equation}\label{eq:dyadic-barriers}
		A(a_k,N)
		=\bigl([R_k-2N,R_k]\cup[-R_k,-R_k+2N]\bigr)
		\cap\mathbb Z.
	\end{equation}
	Each interval has width $2N$, independently of $k$.

\begin{figure}[htbp]
\centering
\resizebox{\linewidth}{!}{%
\begin{tikzpicture}[x=1cm,y=1cm,>=stealth,font=\footnotesize,
    every node/.style={inner sep=2pt},
    axis/.style={draw=figink,line width=.7pt},
    tick/.style={draw=figink,line width=.7pt},
    heading/.style={anchor=west,inner sep=0pt,font=\footnotesize\bfseries}]
 \definecolor{figink}{RGB}{53,66,73}
 \definecolor{figpale}{RGB}{221,238,247}
 \definecolor{figmid}{RGB}{143,188,210}
 \definecolor{figblue}{RGB}{31,91,130}
 \definecolor{figgreen}{RGB}{59,109,92}
 \definecolor{figwarm}{RGB}{150,71,31}
 \node[heading] at (0,1.13) {(a)\enspace Barrier locations ($K\ge5$)};
 \draw[axis] (0,0)--(9.14,0) (9.45,0)--(12.32,0);
 \draw[axis,->] (12.63,0)--(14.85,0) node[right] {$|j|$};
 \foreach \x in {9.19,9.38,12.37,12.56}
   \draw[axis] (\x-.045,-.085)--(\x+.045,.085);
 \draw[draw=figgreen,line width=3pt] (0,0)--(.275,0);
 \draw[tick] (0,-.07)--(0,.08);
 \node[below] at (0,-.07) {$0$};
 \foreach \c/\out/\idx in {1.65/2.2/0,3.85/4.4/1,8.25/8.8/2,11.30/11.85/{K-1}} {
   \fill[figpale] (\c-.55,0) rectangle (\out,.35);
   \fill[figmid] (\c-.275,0) rectangle (\c+.275,.35);
   \draw[draw=figblue,line width=1.15pt] (\c-.55,0)--(\out,0);
   \draw[draw=figblue,line width=.65pt] (\c,.00)--(\c,.47);
   \draw[tick] (\out,-.08)--(\out,.02);
   \node[above,text=figblue] at (\c,.46) {$a_{\idx}$};
   \node[below] at (\out,-.08) {$R_{\idx}$};
 }
 \node[text=figink] at (9.30,.33) {$\cdots$};
 \draw[tick,densely dashed] (13.43,-.07)--(13.43,.45);
 \node[below] at (13.43,-.08) {$R_K$};
 \node[above,text=figink] at (14.02,.12) {far region};
 \begin{scope}[yshift=-2.55cm]
   \node[heading] at (0,1.82) {(b)\enspace First barrier};
   \begin{scope}[x=2.12cm]
     \fill[figpale] (2,0) rectangle (4,.30);
     \fill[figmid] (2.5,0) rectangle (3.5,.30);
     \draw[axis,->] (0,0)--(6.98,0) node[right] {$|j|$};
     \draw[draw=figgreen,line width=3pt] (0,0)--(.5,0);
     \draw[draw=figblue,line width=1.25pt] (2,0)--(4,0);
     \draw[figblue,densely dashed,line width=.75pt] (3,.04)--(3,.94);
     \draw[figwarm,line width=1.1pt,<->] (2.54,.30)
        .. controls (2.75,1.01) and (3.25,1.01) .. (3.46,.30);
     \node[above,text=figwarm] at (3,.94)
       {$\left|\frac{\mathrm d}{\mathrm dt}\mathcal{M}_{>3N}(\widetilde q(t))\right|
          \le\varepsilon T_\varepsilon^{-3}$};
     \foreach \x/\lab in {0/0,.5/{\frac{N}{2}},2/{2N},3/{a_0=3N},4/{R_0=4N}} {
       \draw[tick] (\x,-.07)--(\x,.035);
       \node[below] at (\x,-.075) {$\lab$};
     }
     \node[inner sep=1pt,text=figgreen,font=\small] (initial) at (2,-1.07)
       {$\mathcal{M}_{>2N}(q(0))$};
     \node[inner sep=1pt,text=figblue,font=\small] (later) at (4,-1.07)
       {$\mathcal{M}_{>4N}(q(t))$};
     \path (initial.east)--(later.west) node[midway,inner sep=0pt,font=\small]
       {$+\,\varepsilon T_\varepsilon^{-2}\;\ge$};
     \node[anchor=west,text=figink] at (5.05,-1.07) {$(|t|\le T_\varepsilon)$};
     \draw[figgreen,line width=1.05pt,->] (2,-.65)--(6.84,-.65);
     \draw[figgreen,line width=.55pt] (2,-.65)--(initial.north);
     \draw[figgreen,fill=white,line width=.85pt] (2,-.65) circle[radius=1.8pt];
     \draw[figblue,line width=1.05pt,->] (4,-1.54)--(6.84,-1.54);
     \draw[figblue,line width=.55pt] (later.south)--(4,-1.54);
     \draw[figblue,fill=white,line width=.85pt] (4,-1.54) circle[radius=1.8pt];
   \end{scope}
 \end{scope}
\end{tikzpicture}%
}
\caption{Dyadic barriers. Darker bands mark $A(a_k,\frac{N}{2})$.}
\label{fig:barrier}
\end{figure}
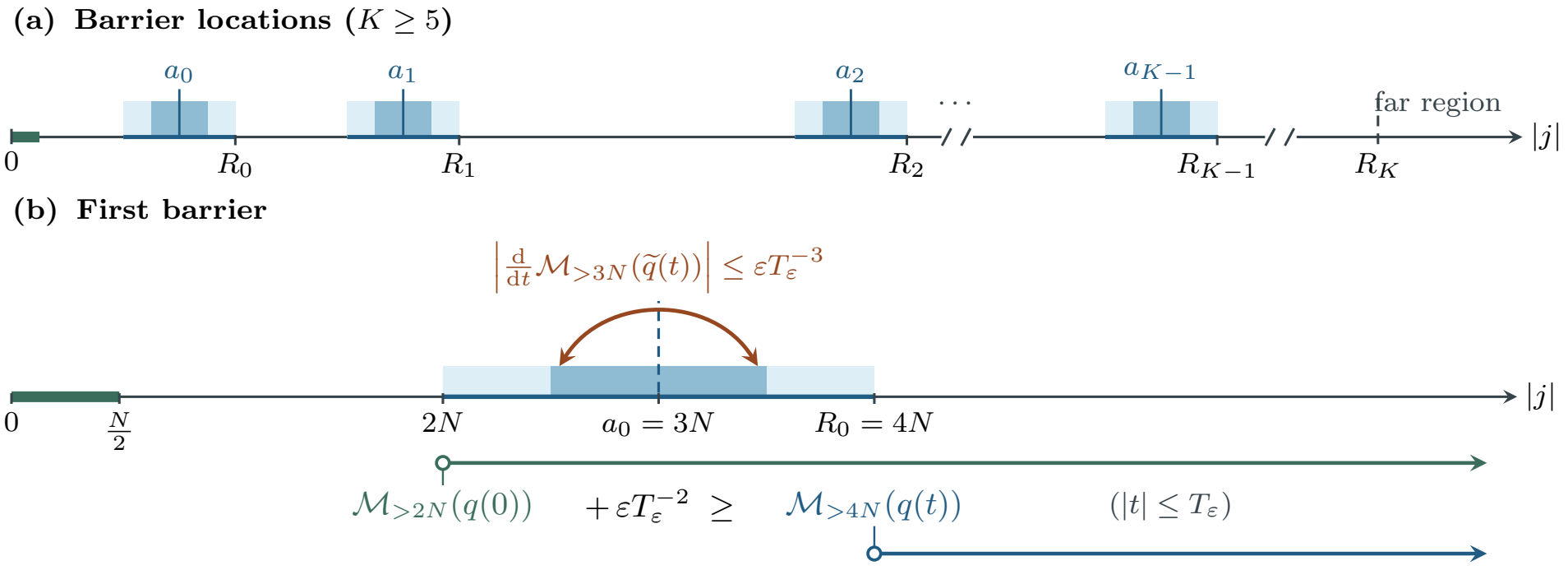

   We apply the  local Birkhoff normal form on $A(0,N)$ to control the weighted sum over $|j|\le \frac{N}{2}$.
   For $|j|>R_K$, we use a propagation estimate in the original coordinates. Figure~\ref{fig:barrier} shows the barriers and the mass estimate at the first scale.

We combine mass conservation with estimates for the weighted sums over the three regions
\[
|j|\le R_0,\qquad R_0<|j|\le R_K,\qquad |j|>R_K.
\]
We construct the normal forms on a common set of potentials $\Omega_\varepsilon$, defined in \eqref{eq:common-event}. Throughout the argument, $|t|\le T_\varepsilon$ and $\left\|q(0)\right\|_{\mathcal H_1}=1$.

\begin{itemize}
	\item[$\bullet$]
	\emph{The central region $|j|\le R_0$ (Lemma~\ref{lem:central-region}).}
	At the origin, a local Birkhoff normal form eliminates	nonresonant terms of total degree at most $M$ in
	$(\varepsilon_1,\varepsilon_2)$ whose supports intersect $|j|\le \frac{N}{2}$.
	In the transformed coordinates, the mass and the weighted sum on this region are almost conserved. Total mass conservation and the near-identity estimate then give
$$
	\left\|q(t)\right\|_2^2
	+\sum_{\substack{j\in\mathbb Z\\|j|\le R_0}}j^2|q_j(t)|^2
	\le64\left\|q(0)\right\|_{\mathcal H_1}^2
	+CN^3\varepsilon^{1-\alpha}.
$$

	\item[$\bullet$]
	\emph{The intermediate region $R_0<|j|\le R_K$ (Lemma~\ref{lem:intermediate-region}).}
	This region consists of the shells
	$R_k<|j|\le R_{k+1}$, $0\le k<K$, and is empty when $K=0$. At each barrier centre $a_k=R_k-N$, the normal form bounds the absolute value of the mass current across $|j|=a_k$ by $\varepsilon T_\varepsilon^{-3}$ in the transformed coordinates. Since the transformation preserves mass and fixes all sites outside the barrier,
	$$
	\mathcal{M}_{>R_k}(q(t))
	\le \mathcal{M}_{>\frac{R_k}{2}}(q(0))
	+\varepsilon T_\varepsilon^{-2}.
$$
	Since $j^2\le4R_k^2$ on the corresponding shell, we sum these estimates with weights $R_k^2$.
	By the minimality of $K$, the sum of the errors is bounded by $CN^2\varepsilon$.

	\item[$\bullet$]
	\emph{The far region $|j|>R_K$ (Lemma~\ref{lem:far-region}).}
	The choice $R_K\ge16\varepsilon_1T_\varepsilon$ gives the following propagation estimate in the original coordinates.
$$
	\mathcal{M}_{>R_k}(q(t))
	\le2\mathcal{M}_{>\frac{R_k}{2}}(q(0))
	+2e^{-\frac{R_k}{4}}\left\|q(0)\right\|_2^2,
	\qquad k\ge K.
$$
	This estimate holds for every potential in $[0,1]^{\mathbb Z}$.
	Its error terms are summable with weights $R_k^2$.
\end{itemize}

The initial masses satisfy
\[
\sum_{k\ge0}R_k^2\mathcal{M}_{>\frac{R_k}{2}}(q(0))
\le\frac{16}{3}\sum_{j\in\mathbb Z}j^2|q_j(0)|^2.
\]
Combining this inequality with the three regional estimates
and the parameter choices gives the bound in
Theorem~\ref{thm:random}.

The construction requires nonresonance at $K+1$ centres, including the origin. Since
$K+1\le C(1+\ln T_\varepsilon)$,
uniform estimates for the exceptional set at each centre, followed by a union bound, give $\meas(\Omega_\varepsilon^c)\le\varepsilon^{\frac{\alpha}{3}}$.

\subsection{Barriers and long-time stability}\label{sec:weighted}

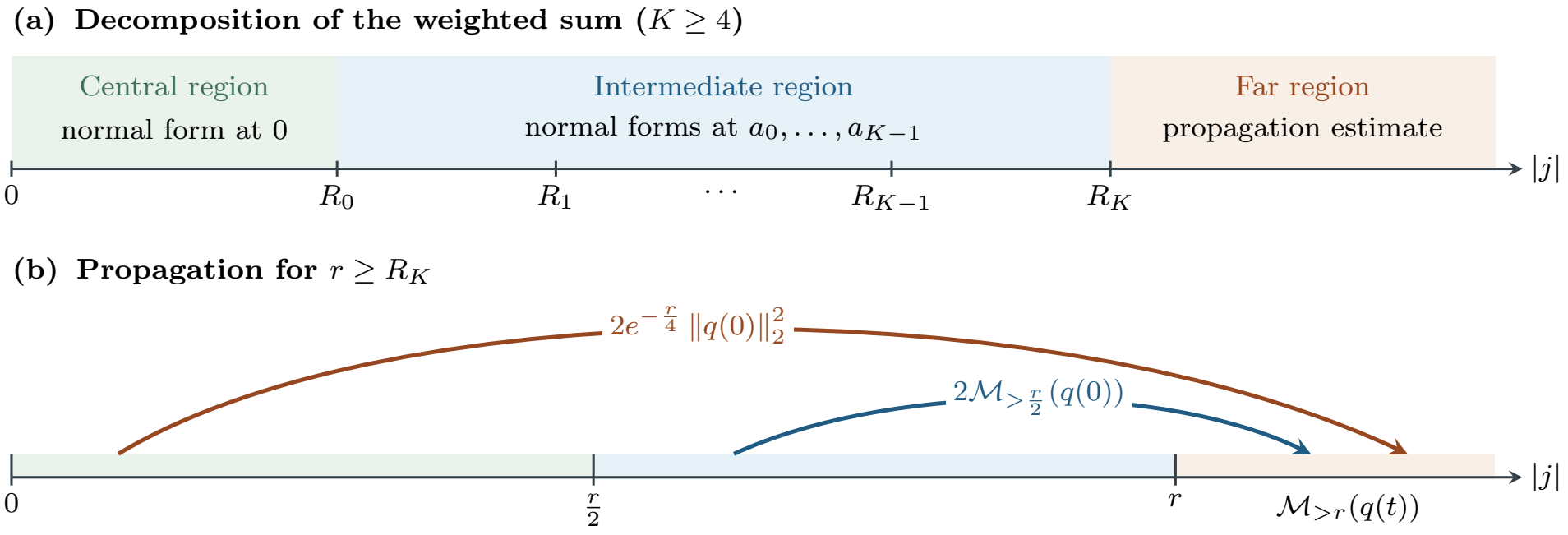
\begin{figure}[htbp]
\centering
\resizebox{\linewidth}{!}{%
\begin{tikzpicture}[x=1cm,y=1cm,>=stealth,font=\footnotesize,
    every node/.style={inner sep=2pt},
    axis/.style={draw=figink,line width=.7pt},
    heading/.style={anchor=west,inner sep=0pt,font=\footnotesize\bfseries}]
 \definecolor{figink}{RGB}{53,66,73}
 \definecolor{figblue}{RGB}{31,91,130}
 \definecolor{figgreen}{RGB}{59,109,92}
 \definecolor{figwarm}{RGB}{150,71,31}
 \definecolor{figpale}{RGB}{230,241,248}
 \definecolor{figmint}{RGB}{234,242,236}
 \definecolor{figsand}{RGB}{248,239,230}
 \node[heading] at (0,1.45) {(a)\enspace Decomposition of the weighted sum ($K\ge4$)};
 \fill[figmint] (0,0) rectangle (3.20,1.11);
 \fill[figpale] (3.20,0) rectangle (10.80,1.11);
 \fill[figsand] (10.80,0) rectangle (14.58,1.11);
 \node[text=figgreen] at (1.60,.79) {Central region};
 \node[text=figblue] at (7,.79) {Intermediate region};
 \node[text=figwarm] at (12.69,.79) {Far region};
 \node at (1.60,.39) {normal form at $0$};
 \node at (7,.39) {normal forms at $a_0,\ldots,a_{K-1}$};
 \node at (12.69,.39) {propagation estimate};
 \draw[axis,->] (0,0)--(14.85,0) node[right] {$|j|$};
 \foreach \x/\lab in {0/0,3.2/{R_0},5.35/{R_1},8.65/{R_{K-1}},10.8/{R_K}} {
   \draw[axis] (\x,-.075)--(\x,.08);
   \node[below] at (\x,-.085) {$\lab$};
 }
 \node[below] at (7,-.09) {$\cdots$};
 \begin{scope}[yshift=-3.03cm]
   \node[heading] at (0,2.02) {(b)\enspace Propagation for $r\ge R_K$};
   \fill[figmint] (0,-.02) rectangle (5.72,.23);
   \fill[figpale] (5.72,-.02) rectangle (11.44,.23);
   \fill[figsand] (11.44,-.02) rectangle (14.58,.23);
   \draw[axis,->] (0,0)--(14.85,0) node[right] {$|j|$};
   \foreach \x/\lab in {0/0,5.72/{\frac{r}{2}},11.44/r} {
     \draw[axis] (\x,-.08)--(\x,.23);
     \node[below] at (\x,-.085) {$\lab$};
   }
   \draw[figwarm,->,line width=1.15pt] (1.05,.23)
      .. controls (3.75,1.86) and (10.25,1.86) .. (13.72,.23);
   \node[fill=white,text=figwarm] at (6.75,1.50)
      {$2e^{-\frac{r}{4}}\left\|q(0)\right\|_2^2$};
   \draw[figblue,->,line width=1.15pt] (7.10,.23)
      .. controls (8.65,.94) and (11.30,.94) .. (12.77,.23);
   \node[fill=white,text=figblue] at (10.10,.79)
      {$2\mathcal{M}_{>\frac{r}{2}}(q(0))$};
   \node[below] at (13.14,-.085)
      {$\mathcal{M}_{>r}(q(t))$};
 \end{scope}
\end{tikzpicture}%
}
\caption{The three regions and the two contributions to \eqref{eq:far-propagation}.}
\label{fig:regions}
\end{figure}

Figure~\ref{fig:regions} shows the three regions in the decomposition
\begin{equation}\label{eq:three-regions}
	\begin{aligned}
		\left\|q(t)\right\|_{\mathcal H_1}^2
		&=\left\|q(t)\right\|_2^2
		+\sum_{\substack{j\in\mathbb Z\\|j|\le R_0}}j^2|q_j(t)|^2\\
		&\quad+\sum_{\substack{j\in\mathbb Z\\R_0<|j|\le R_K}}j^2|q_j(t)|^2
		+\sum_{\substack{j\in\mathbb Z\\|j|>R_K}}j^2|q_j(t)|^2.
	\end{aligned}
\end{equation}

For $|t|\le T_\varepsilon$, with $T_\varepsilon$ defined in
	\eqref{eq:time}, we estimate the three sums in
	\eqref{eq:three-regions} separately. The normal form is used at
	the origin and at the barrier centres $a_k$, $0\le k<K$. Set
	\begin{equation}\label{eq:common-event}
		\Omega_\varepsilon
		=\Omega_0\cap\bigcap_{0\le k<K}\Omega_{a_k}.
	\end{equation}
	When $K=0$, the middle sum is empty and $\Omega_\varepsilon=\Omega_0$.
	Throughout this section, assume that $v\in\Omega_\varepsilon$ and
	$q(0)\in\mathcal H_1$ with $\left\|q(0)\right\|_2\le1$.

	To estimate the remainder in \eqref{eq:nf-remainder}, we use \eqref{Mparams} and \eqref{eq:rand-time} to obtain
$$
	\frac{M}{2}|\ln\varepsilon|
	\ge \frac{|\ln\varepsilon|^2}{400\ln|\ln\varepsilon|}
	=15\ln T_\varepsilon.
$$
	Since $N=M^2$ and $\ln(CN)=o(\ln T_\varepsilon)$, it follows that
	\begin{equation}\label{eq:time-flux}
		CN\varepsilon^{\frac{M+2}{2}}
		=\varepsilon\,CN\varepsilon^{\frac{M}{2}}
		\le\varepsilon\,CN T_\varepsilon^{-15}
		\le\varepsilon T_\varepsilon^{-3},
\end{equation}
for sufficiently small $\varepsilon$.

\subsection{The central region \texorpdfstring{$|j|\le R_0$}{|j| <= R0}}
\begin{lemma}\label{lem:central-region}
For $|t|\le T_\varepsilon$, one has
\begin{equation}\label{eq:core-bound}
 \left\|q(t)\right\|_2^2+\sum_{\substack{j\in\mathbb Z\\|j|\le R_0}}j^2|q_j(t)|^2
 \le64\left\|q(0)\right\|_{\mathcal H_1}^2
       +CN^3\varepsilon^{1-\alpha}.
\end{equation}
\end{lemma}
\begin{proof}
		Since $j^2\le R_0^2$ for $|j|\le R_0$, conservation of mass gives
		\begin{align}\label{eq:jR0}
			\left\|q(t)\right\|_2^2+\sum_{\substack{j\in\mathbb Z\\|j|\le R_0}}j^2|q_j(t)|^2
			&\le \left\|q(0)\right\|_2^2
			+\sum_{\substack{j\in\mathbb Z\\|j|\le \frac{N}{2}}}j^2|q_j(t)|^2
			+R_0^2 \mathcal{M}_{>\frac{N}{2}}(q(t))\\
			&=(1+R_0^2)\left\|q(0)\right\|_2^2
			+\sum_{\substack{j\in\mathbb Z\\|j|\le \frac{N}{2}}}(j^2-R_0^2)|q_j(t)|^2.
		\end{align}
		Since $R_0^2=16N^2\le64j^2$ for $|j|>\frac{N}{2}$, to prove
		\eqref{eq:core-bound} it suffices to show that
		\[
		\sum_{\substack{j\in\mathbb Z\\|j|\le \frac{N}{2}}}(j^2-R_0^2)|q_j(t)|^2
		\le \sum_{\substack{j\in\mathbb Z\\|j|\le \frac{N}{2}}}(j^2-R_0^2)|q_j(0)|^2
		+CN^3\varepsilon^{1-\alpha}.
		\]

		As $v\in\Omega_\varepsilon\subset\Omega_0$, we apply Theorem~\ref{thm:local-BNF} at $a=0$ and write $q=\Gamma\widetilde q$. Then $\widetilde q$ evolves under $H_{M+1}=H_1\circ\Gamma$, with
		$\left\|\widetilde q(t)\right\|_2=\left\|q(t)\right\|_2=\left\|q(0)\right\|_2\le1$.
		For $|j|\le \frac{N}{2}$, every monomial with $n_j\ne n'_j$ is
		nonresonant and its support meets $A(0,\frac{N}{2})$ at $j$. Hence
		\eqref{eq:nf-elimination} gives
		\[
		\{I_j,P_{M+1,\ell}\}=0,
		\quad  |j|\le \frac{N}{2},\ 1\le\ell\le M.
		\]
		By \eqref{eq:nf-Poisson}, \eqref{eq:nf-remainder}, and \eqref{eq:time-flux},
		\begin{align}\label{eq:R0}
			\left|\frac{\mathrm d}{\mathrm dt}
			\sum_{\substack{j\in\mathbb Z\\|j|\le \frac{N}{2}}}(j^2-R_0^2)|\widetilde q_j(t)|^2\right|&=
			\left|\sum_{\ell\ge M+1}\sum_{\substack{j\in\mathbb Z\\|j|\le \frac{N}{2}}}
			(j^2-R_0^2)\{I_j,P_{M+1,\ell}\}(\widetilde q(t))\right|\nonumber\\
		&\le R_0^2\sum_{\ell\ge M+1}
			\sum_{\supp\bm{n}\cap A(0,\frac{N}{2})\ne\varnothing}
			|P_{M+1,\ell}(\bm{n})|\sum_{\substack{j\in\mathbb Z\\|j|\le \frac{N}{2}}}|n_j-n'_j|\nonumber\\
		&\le R_0^2\sum_{\ell\ge M+1}
			\left\|P_{M+1,\ell}\right\|_{0,N,3}
			\le R_0^2\varepsilon T_\varepsilon^{-3},
		\end{align}
		where we used $|\widetilde q^n\overline{\widetilde q}^{\,n'}|\le1$ and
		$\sum_{\substack{j\in\mathbb Z\\|j|\le \frac{N}{2}}}|n_j-n'_j|\le |\bm{n}|$.

		To return to the original coordinates, Cauchy-Schwarz and
		\eqref{eq:nf-near-identity} give
		\begin{align}\label{eq:R01}
			\left|\sum_{\substack{j\in\mathbb Z\\|j|\le \frac{N}{2}}}(j^2-R_0^2)
			\bigl(|q_j|^2-|\widetilde q_j|^2\bigr)\right|
			&\le R_0^2\sum_{\substack{j\in\mathbb Z\\|j|\le \frac{N}{2}}}
			|q_j-\widetilde q_j|(|q_j|+|\widetilde q_j|)\nonumber\\
			&\le R_0^2\left\|q-\widetilde q\right\|_2
			\left(\left\|q\right\|_2+\left\|\widetilde q\right\|_2\right)\nonumber\\
			&\le CR_0^2N\varepsilon^{1-\alpha}.
		\end{align}
		Integrating \eqref{eq:R0} and applying \eqref{eq:R01} at $0$ and $t$ gives, for $|t|\le T_\varepsilon$,
		\[
		\begin{aligned}
			\left|\sum_{\substack{j\in\mathbb Z\\|j|\le \frac{N}{2}}}(j^2-R_0^2)
			\bigl(|q_j(t)|^2-|q_j(0)|^2\bigr)\right|
			&\le CR_0^2N\varepsilon^{1-\alpha}
			+R_0^2|t|\varepsilon T_\varepsilon^{-3}\\
			&\le CN^3\varepsilon^{1-\alpha},
		\end{aligned}
		\]
		since $R_0=4N$ and $T_\varepsilon\ge1$.
		Substituting this estimate into \eqref{eq:jR0} yields
	$$
		\begin{aligned}
			\left\|q(t)\right\|_2^2+\sum_{\substack{j\in\mathbb Z\\|j|\le R_0}}j^2|q_j(t)|^2
			&\le \left\|q(0)\right\|_2^2
			+\sum_{\substack{j\in\mathbb Z\\|j|\le \frac{N}{2}}}j^2|q_j(0)|^2\\
			&\quad+R_0^2 \mathcal{M}_{>\frac{N}{2}}(q(0))+CN^3\varepsilon^{1-\alpha}\\
			&\le 64\left\|q(0)\right\|_{\mathcal H_1}^2
			+CN^3\varepsilon^{1-\alpha},
		\end{aligned}
	$$
		as claimed.
\end{proof}

\subsection{The intermediate region \texorpdfstring{$R_0<|j|\le R_K$}{R0 < |j| <= RK}}
\begin{lemma}\label{lem:intermediate-region}
For $|t|\le T_\varepsilon$, one has
\begin{equation}\label{eq:middle-bound}
 \sum_{\substack{j\in\mathbb Z\\R_0<|j|\le R_K}}j^2|q_j(t)|^2
 \le4\sum_{0\le k<K}R_k^2\mathcal{M}_{>\frac{R_k}{2}}(q(0))
       +CN^2\varepsilon.
\end{equation}
\end{lemma}
\begin{proof}
	Since $R_{k+1}=2R_k$,
$$
	\begin{aligned}
		\sum_{\substack{j\in\mathbb Z\\R_0<|j|\le R_K}}j^2|q_j(t)|^2
		&=\sum_{0\le k<K}\sum_{\substack{j\in\mathbb Z\\R_k<|j|\le R_{k+1}}}j^2|q_j(t)|^2\\
		&\le4\sum_{0\le k<K}R_k^2 \mathcal{M}_{>R_k}(q(t)).
	\end{aligned}
$$
	We first show that, for $0\le k<K$ and $|t|\le T_\varepsilon$,
	$$
	\mathcal{M}_{>R_k}(q(t))
	\le \mathcal{M}_{>\frac{R_k}{2}}(q(0))+\varepsilon T_\varepsilon^{-2}.
$$

	Fix $0\le k<K$. Apply Theorem~\ref{thm:local-BNF} at $a_k=R_k-N$ and
	write $q=\Gamma\widetilde q$. By \eqref{eq:nf-mass-commutation} and the coefficient estimate used in Lemma~\ref{lem:central-region},
	\[
	\begin{aligned}
		\left|\frac{\mathrm d}{\mathrm dt}\mathcal{M}_{>a_k}(\widetilde q(t))\right|
		&=\left|\sum_{\ell\ge M+1}
		\{\mathcal{M}_{>a_k},P_{M+1,\ell}\}(\widetilde q(t))\right|\\
		&\le\sum_{\ell\ge M+1}\left\|P_{M+1,\ell}\right\|_{a_k,N,3}
		\le\varepsilon T_\varepsilon^{-3},
	\end{aligned}
	\]
	where the last inequality follows from \eqref{eq:nf-remainder}
	and \eqref{eq:time-flux}.

	Since
$$
	A(a_k,\frac{N}{2}+M)\subset\{j\in\mathbb Z:R_k-2N<|j|<R_k\},
	\qquad \frac{R_k}{2}\le R_k-2N<a_k<R_k,
$$
	we have $q_j=\widetilde q_j$ for $|j|\le \frac{R_k}{2}$ and for $|j|\ge R_k$.
	Therefore,
$$
	\begin{aligned}
		\mathcal{M}_{>R_k}(q(t))
		&=\mathcal{M}_{>R_k}(\widetilde q(t))
		\le \mathcal{M}_{>a_k}(\widetilde q(t))\\
		&\le \mathcal{M}_{>a_k}(\widetilde q(0))+|t|\varepsilon T_\varepsilon^{-3}\\
		&=\left\|q(0)\right\|_2^2-\sum_{\substack{j\in\mathbb Z\\|j|\le a_k}}|\widetilde q_j(0)|^2
		+|t|\varepsilon T_\varepsilon^{-3}\\
		&\le\left\|q(0)\right\|_2^2-\sum_{\substack{j\in\mathbb Z\\|j|\le \frac{R_k}{2}}}|q_j(0)|^2
		+|t|\varepsilon T_\varepsilon^{-3}\\
		&\le \mathcal{M}_{>\frac{R_k}{2}}(q(0))+\varepsilon T_\varepsilon^{-2}.
	\end{aligned}
$$
	Finally, $R_k<16\varepsilon_1T_\varepsilon$ for $k<K$ by
	\eqref{eq:radii}. Since $R_{k+1}^2=4R_k^2$,
	$$
	\sum_{0\le k<K}R_k^2
	\le (16\varepsilon_1T_\varepsilon)^2\sum_{m\ge0}4^{-m}
	=\frac{4}{3}(16\varepsilon_1T_\varepsilon)^2.
$$
	Substituting into the shell estimate yields
$$
	\begin{aligned}
		\sum_{\substack{j\in\mathbb Z\\R_0<|j|\le R_K}}j^2|q_j(t)|^2
		&\le4\sum_{0\le k<K}R_k^2 \mathcal{M}_{>\frac{R_k}{2}}(q(0))
		+4\varepsilon T_\varepsilon^{-2}\sum_{0\le k<K}R_k^2\\
		&\le4\sum_{0\le k<K}R_k^2 \mathcal{M}_{>\frac{R_k}{2}}(q(0))
		+CN^2\varepsilon,
	\end{aligned}
$$
	which proves \eqref{eq:middle-bound}.
\end{proof}

\subsection{The far region \texorpdfstring{$|j|>R_K$}{|j| > RK}}
\begin{lemma}\label{lem:far-region}
For $|t|\le T_\varepsilon$, one has
\begin{equation}\label{eq:far-bound}
 \sum_{\substack{j\in\mathbb Z\\|j|>R_K}}j^2|q_j(t)|^2
 \le8\sum_{k\ge K}R_k^2\mathcal{M}_{>\frac{R_k}{2}}(q(0))
       +CN^2e^{-N}.
\end{equation}
\end{lemma}

	\begin{proof}
		Since $R_{k+1}=2R_k$,
		\begin{align}\label{eq:far-shells}
			\sum_{\substack{j\in\mathbb Z\\|j|>R_K}}j^2|q_j(t)|^2
			&=\sum_{k\ge K}\sum_{\substack{j\in\mathbb Z\\R_k<|j|\le R_{k+1}}}j^2|q_j(t)|^2\nonumber\\
			&\le 4\sum_{k\ge K}R_k^2\mathcal{M}_{>R_k}(q(t)).
		\end{align}
		We first prove that, for $r\ge R_K$ and $|t|\le T_\varepsilon$,
		\begin{equation}\label{eq:far-propagation}
			\mathcal{M}_{>r}(q(t))
			\le 2\mathcal{M}_{>\frac{r}{2}}(q(0))
			+2e^{-\frac{r}{4}}\left\|q(0)\right\|_2^2.
		\end{equation}

		For the given solution $q$, let $u$ solve
		\begin{equation}\label{eq:far-linear}
 \begin{aligned}
 \mathrm i\dot u_j
   &=\bigl(v_j+\varepsilon_2|q_j(t)|^2\bigr)u_j
      +\varepsilon_1(u_{j-1}+u_{j+1}),\qquad j\in\mathbb Z,\\
 u_j(0)
   &=\begin{cases}
       q_j(0), & |j|\le\frac{r}{2},\\
       0,      & |j|>\frac{r}{2}.
     \end{cases}
 \end{aligned}
\end{equation}
By \eqref{eq} and \eqref{eq:far-linear}, $q-u$ satisfies
		the same linear equation. Thus
		\[
		\left\|q(t)-u(t)\right\|_2^2
		=\left\|q(0)-u(0)\right\|_2^2
		=\sum_{\substack{j\in\mathbb Z\\|j|>\frac{r}{2}}}|q_j(0)|^2
		=\mathcal{M}_{>\frac{r}{2}}(q(0)).
		\]
		It follows that
		\begin{equation}\label{eq:far-split}
			\begin{aligned}
				\mathcal{M}_{>r}(q(t))
				&\le 2\mathcal{M}_{>r}(u(t))+2\left\|q(t)-u(t)\right\|_2^2\\
				&=2\mathcal{M}_{>r}(u(t))+2\mathcal{M}_{>\frac{r}{2}}(q(0)).
			\end{aligned}
		\end{equation}
		It remains to bound $\mathcal{M}_{>r}(u(t))$.

		Set $w_j=\min\{1,e^{|j|-r}\}$. Then
	\begin{align}\label{eq:wj}
		&w_j=1 \quad (|j|>r),\qquad
		w_j\le e^{-\frac{r}{2}} \quad (|j|\le\frac{r}{2}),\nonumber\\
		&|w_{j+1}-w_j|\le(e-1)\min\{w_j,w_{j+1}\}.
	\end{align}
		By \eqref{eq:far-linear} and \eqref{eq:wj},
		\[
		\begin{aligned}
			\left|\frac{\mathrm d}{\mathrm dt}\sum_{j\in\mathbb Z} w_j|u_j(t)|^2\right|
			&=2\varepsilon_1
			\left|\sum_{j\in\mathbb Z}(w_j-w_{j+1})
			\operatorname{Im}(\bar u_j u_{j+1})\right|\\
			&\le(e-1)\varepsilon_1
			\sum_{j\in\mathbb Z}\bigl(w_j|u_j|^2+w_{j+1}|u_{j+1}|^2\bigr)\\
			&\le4\varepsilon_1\sum_{j\in\mathbb Z}w_j|u_j|^2.
		\end{aligned}
		\]
		Gr\"onwall's inequality and the initial condition in \eqref{eq:far-linear}
		now give
	$$
		\begin{aligned}
			\mathcal{M}_{>r}(u(t))
			&\le\sum_{j\in\mathbb Z}w_j|u_j(t)|^2\\
			&\le e^{4\varepsilon_1|t|}
			\sum_{\substack{j\in\mathbb Z\\|j|\le\frac{r}{2}}}w_j|q_j(0)|^2\\
			&\le e^{-\frac{r}{2}+4\varepsilon_1|t|}
			\left\|q(0)\right\|_2^2
			\le e^{-\frac{r}{4}}\left\|q(0)\right\|_2^2,
		\end{aligned}
	$$
		since $4\varepsilon_1|t|\le\frac{R_K}{4}\le\frac{r}{4}$ by
		\eqref{eq:radii}. Substitution into \eqref{eq:far-split} proves
		\eqref{eq:far-propagation}.

		Since $R_k=2^k\cdot4N$ and $2^k\ge k+1$,
	$$
		\begin{aligned}
			\sum_{k\ge K}R_k^2e^{-\frac{R_k}{4}}
			&=16N^2\sum_{k\ge K}4^k e^{-2^kN}\\
			&\le16N^2\sum_{k\ge K}4^k e^{-(k+1)N}\\
			&\le16N^2e^{-N}\sum_{k\ge0}(4e^{-N})^k
			\le32N^2e^{-N},
		\end{aligned}
	$$
		where the last inequality follows from $4e^{-N}\le\frac{1}{2}$.
		Applying \eqref{eq:far-propagation} with $r=R_k$ in
		\eqref{eq:far-shells}, we obtain
	$$
		\begin{aligned}
			\sum_{\substack{j\in\mathbb Z\\|j|>R_K}}j^2|q_j(t)|^2
			&\le 8\sum_{k\ge K}R_k^2\mathcal{M}_{>\frac{R_k}{2}}(q(0))
			+8\left\|q(0)\right\|_2^2
			\sum_{k\ge K}R_k^2e^{-\frac{R_k}{4}}\\
			&\le 8\sum_{k\ge K}R_k^2\mathcal{M}_{>\frac{R_k}{2}}(q(0))
			+CN^2e^{-N},
		\end{aligned}
	$$
		where $\left\|q(0)\right\|_2\le1$. This proves \eqref{eq:far-bound}.
	\end{proof}

\begin{proof}[Proof of Theorem~\ref{thm:random}]
		Let $\Omega_\varepsilon$ be the set in \eqref{eq:common-event}.
		By Lemma~\ref{lem:measure},
		$\meas(\Omega_\varepsilon^c)\le\varepsilon^{\frac{\alpha}{3}}$.
		Fix $v\in\Omega_\varepsilon$ and a solution with
		$\left\|q(0)\right\|_{\mathcal H_1}=1$.

		Substituting \eqref{eq:core-bound}, \eqref{eq:middle-bound} and
		\eqref{eq:far-bound} into \eqref{eq:three-regions}, we obtain, for
		$|t|\le T_\varepsilon$,
		\[
		\begin{aligned}
			\left\|q(t)\right\|_{\mathcal H_1}^2
			&\le 64
			+4\sum_{0\le k<K}R_k^2\mathcal{M}_{>\frac{R_k}{2}}(q(0))
			+8\sum_{k\ge K}R_k^2\mathcal{M}_{>\frac{R_k}{2}}(q(0))\\
			&\quad+C\left(N^3\varepsilon^{1-\alpha}
			+N^2\varepsilon+N^2e^{-N}\right)\\
			&\le 64+8\sum_{k\ge0}R_k^2\mathcal{M}_{>\frac{R_k}{2}}(q(0))
			+C\left(N^3\varepsilon^{1-\alpha}
			+N^2\varepsilon+N^2e^{-N}\right).
		\end{aligned}
		\]
		Using \eqref{eq:tail-mass} and changing the order of summation, we obtain
		\[
		\sum_{k\ge0}R_k^2\mathcal{M}_{>\frac{R_k}{2}}(q(0))
		=\sum_{\substack{j\in\mathbb Z\\|j|>\frac{R_0}{2}}}|q_j(0)|^2
		\sum_{\substack{k\ge0\\R_k<2|j|}}R_k^2.
		\]
		For each such $j$, let $m$ be the largest integer satisfying
		$R_m<2|j|$. Since $R_k=2^kR_0$ by \eqref{eq:radii},
	$$
		\sum_{\substack{k\ge0\\R_k<2|j|}}R_k^2
		=\sum_{k=0}^{m}R_k^2
		=\frac{4R_m^2-R_0^2}{3}
		\le\frac{4}{3}R_m^2
		\le\frac{16}{3}j^2.
	$$
		It follows that
	$$
		\sum_{k\ge0}R_k^2\mathcal{M}_{>\frac{R_k}{2}}(q(0))
		\le\frac{16}{3}\sum_{j\in\mathbb Z} j^2|q_j(0)|^2
		\le\frac{16}{3}\left\|q(0)\right\|_{\mathcal H_1}^2=\frac{16}{3}.
	$$

		By \eqref{eq:rand-MN}, $N\to\infty$ and $N\le(1+|\ln\varepsilon|)^2$
as $\varepsilon\to0$. Hence, for all sufficiently small $\varepsilon$,
$$
 \sup_{|t|\le T_\varepsilon}\left\|q(t)\right\|_{\mathcal H_1}^2
		\le 64+8\cdot\frac{16}{3}+1
		=\frac{320}{3}+1<11^2.
	$$
	
	For general initial data with
	$0<h:=\|q(0)\|_{\mathcal H_1}\le1$,
	set $u=q/h$. Then $\|u(0)\|_{\mathcal H_1}=1$,
	and $u$ satisfies the same equation with
	$\varepsilon_2$ replaced by $h^2\varepsilon_2$.
	Since
	$$
	|\varepsilon_1|+h^2|\varepsilon_2|
	\le\varepsilon,
$$
	the preceding estimate applies to $u$ on the
	same nonresonant set and time interval. Hence
	\begin{equation}\label{eq:qp-uniform-bound}
		\sup_{|t|\le T_\varepsilon}
		\|q(t)\|_{\mathcal H_1}
		\le11\|q(0)\|_{\mathcal H_1}.
	\end{equation}
\end{proof}

\subsection{Measure of the exceptional set}\label{sec:measure}

For each multi-index $\bm{n}\notin\mathcal N$, let
\[
 \mathcal R(\bm{n})
 =\left\{v\in[0,1]^{\mathbb Z}:
       \left|\sum_{j\in\mathbb Z}(n_j-n'_j)v_j\right|<\varepsilon^\alpha\right\}.
\]
By \eqref{eq:nonres},
$$
 \Omega_a^c
 =\bigcup_{\substack{\bm{n}\notin\mathcal N,\ \supp\bm{n}\cap A(a,\frac{N}{2})\ne\varnothing\\
                     \Delta(\bm{n})\le M,\ 2\le|\bm{n}|\le2M+2}}
       \mathcal R(\bm{n}).
$$
In this union, $\supp\bm{n}\subset A(a,\frac{N}{2}+M)$
and $|\bm{n}|\le2M+2$, so the union is finite and $\Omega_a$ is measurable.

\begin{lemma}\label{lem:measure}
Let $M,N$ satisfy \eqref{eq:rand-MN}. For every integer $a\ge0$,
\[
 \meas(\Omega_a^c)
 \le4(N+M+1)2^{4M+4}\varepsilon^\alpha.
\]
Consequently, for sufficiently small $\varepsilon$ depending only on $\alpha$,
the set in \eqref{eq:common-event} satisfies
\[
 \meas(\Omega_\varepsilon^c)\le\varepsilon^{\frac{\alpha}{3}}.
\]
\end{lemma}

\begin{proof}
	For each $\bm{n}$ in the union defining $\Omega_a^c$, choose $i$ with
	$n_i\ne n'_i$. By Fubini's theorem,
$$
	\meas\mathcal R(\bm{n})
	\le \frac{2\varepsilon^\alpha}{|n_i-n'_i|}
	\le 2\varepsilon^\alpha.
$$
	To count the indices $\bm{n}$, first fix the site
	$b=\min\supp\bm{n}$. Since $\Delta(\bm{n})\le M$,
$$
	\supp\bm{n}\subset\{b,b+1,\ldots,b+M\}.
$$
	This interval meets $A(a,\frac{N}{2})$, so
$$
	b\in
	\left[a-\frac{N}{2}-M,a+\frac{N}{2}\right]
	\cup
	\left[-a-\frac{N}{2}-M,-a+\frac{N}{2}\right].
$$
	Hence there are at most $2(N+M+1)$ choices for $b$.

	For fixed $b$, choosing $d=|\bm{n}|$ factors, with repetition and without
	regard to order, from the $2M+2$ variables $q_j,\bar q_j$,
	$b\le j\le b+M$, gives at most $\binom{2M+1+d}{d}$ admissible
	indices of degree $d$. Summing over $b$ and $d$, we obtain
	\[
	\begin{aligned}
		\meas(\Omega_a^c)
		&\le 2(N+M+1)\cdot 2\varepsilon^\alpha
		\sum_{d=2}^{2M+2}\binom{2M+1+d}{d}\\
		&\le 4(N+M+1)\varepsilon^\alpha
		\sum_{d=0}^{4M+4}\binom{4M+4}{d}\\
		&=4(N+M+1)2^{4M+4}\varepsilon^\alpha.
	\end{aligned}
	\]

Summing over the origin and the $K$ barrier centres in \eqref{eq:common-event} gives
\begin{align*}
	\meas(\Omega_\varepsilon^c)
	&\le \meas(\Omega_0^c)
	+\sum_{0\le k<K}\meas(\Omega_{a_k}^c)\\
	&\le 4(K+1)(N+M+1)2^{4M+4}\varepsilon^\alpha\\
	&\le \varepsilon^{-\frac{2\alpha}{3}}\varepsilon^\alpha
	=\varepsilon^{\frac{\alpha}{3}},
\end{align*}
where we used
$K+1\le C(1+\ln T_\varepsilon)\le C(1+|\ln\varepsilon|)^2$ from \eqref{eq:radii} and \eqref{eq:time}. Indeed, since $N=M^2$ and $M=O\bigl(\frac{|\ln\varepsilon|}{\ln|\ln\varepsilon|}\bigr)$ by \eqref{Mparams},
\[
\begin{aligned}
	\ln\!\left(4(K+1)(N+M+1)2^{4M+4}\right)
	&\le C+4\ln(1+|\ln\varepsilon|)+(4M+4)\ln 2\\
	&\le \frac{2\alpha}{3}|\ln\varepsilon|
\end{aligned}
\]
for all sufficiently small $\varepsilon$ depending only on $\alpha$.
\end{proof}

\section{Long-Time Localization for Quasi-Periodic Potentials}
\label{sec:qp-proof}

In this section, we prove Theorem~\ref{thm:quasiperiodic}.
The construction of spatial barriers and the subsequent
dynamical estimates follow the same arguments as in
Section~3. The main difference lies in the measure
estimates for the local nonresonance conditions.

Throughout this section, we consider
$$
v_j=\cos(\theta+j\omega),\qquad j\in\mathbb Z,
$$
where $(\theta,\omega)\in\mathbb T^2$.
Let $\mathbb P$ denote the normalized Lebesgue
measure in $\omega$ on $\mathbb T$.

Recall that
$$
L=|\ln\varepsilon|,\qquad
M=\lfloor L^\mu\rfloor,\qquad N=M^2,
\qquad 0<\mu,\alpha<\frac12,
$$
and
$$
T_\varepsilon=\exp\left(\frac14 LM\right),
\qquad
\nu_\varepsilon=N^2\varepsilon^{(M+2)/2}.
$$
We introduce the auxiliary normal form parameters
\begin{equation}\label{eq:qp-auxiliary-parameters}
	\widetilde M=2M,\qquad
	\widetilde N=\widetilde M^2,
	\qquad \delta=\varepsilon^\alpha.
\end{equation}
Since $\widetilde M \sim L^\mu$, the smallness
condition \eqref{eq:nf-smallness} holds for
sufficiently small $\varepsilon$. Moreover,
\begin{equation}\label{eq:qp-remainder-smallness}
	\begin{aligned}
		C\widetilde N
		\varepsilon^{(\widetilde M+2)/2}
		&=C\widetilde N\varepsilon
		\exp(-LM)\\
		&=C\widetilde N\varepsilon T_\varepsilon^{-4}\\
		&\le\varepsilon T_\varepsilon^{-3}.
	\end{aligned}
\end{equation}
Thus the remainder estimate required in Section~3
is satisfied with these auxiliary parameters.

\subsection{Uniform nonresonance estimates}
\label{subsec:qp-nonresonance}

For each integer $a\ge0$, define
\[
B_a=A(a,\widetilde N),
\qquad
C_a=A(a,\widetilde N/2).
\]
We say that $a$ is a good center for $(\theta,\omega)$
if
\begin{equation}\label{eq:qp-good-center}
	\left|
	\sum_{j\in\mathbb Z}
	(n_j-n_j')\cos(\theta+j\omega)
	\right|
	\ge\delta
\end{equation}
for every gauge-invariant multi-index
$\mathbf n=(n,n')\notin\mathcal N$ satisfying
\[
\operatorname{supp}\mathbf n\cap C_a
\ne\emptyset,\qquad
\Delta(\mathbf n)\le\widetilde M,\qquad
2\le|\mathbf n|\le2\widetilde M+2.
\]
This is precisely the local nonresonance condition
of Section~2 with $M,N$ replaced by
$\widetilde M,\widetilde N$.

We first recall the Nazarov--Tur\'an inequality.

\begin{lemma}[Nazarov--Tur\'an inequality]
	\label{lem:qp-nazarov-turan}
	Let
	\[
	P(\omega)=\sum_{\ell=1}^s
	b_\ell e^{\mathrm i\lambda_\ell\omega},
	\qquad s\ge2,
	\]
	where the $\lambda_\ell$ are distinct integers
	and $b_\ell\ne0$.
	There exists an absolute constant $C>0$ such that,
	for every measurable set $E\subset\mathbb T$
	with $\mathbb P(E)>0$,
	\[
	\|P\|_{L^\infty(\mathbb T)}
	\le
	\left(\frac{C}{\mathbb P(E)}\right)^{s-1}
	\|P\|_{L^\infty(E)}.
	\]
	In particular, for
	$0<u<\|P\|_{L^\infty(\mathbb T)}$,
	\begin{equation}\label{eq:qp-sublevel}
		\mathbb P\{\omega:|P(\omega)|<u\}
		\le C
		\left(
		\frac{u}{\|P\|_{L^\infty(\mathbb T)}}
		\right)^{1/(s-1)}.
	\end{equation}
\end{lemma}

The constant in \eqref{eq:qp-sublevel} is independent
of the magnitudes of the frequencies $\lambda_\ell$.
This allows us to obtain a uniform nonresonance
estimate at arbitrary barrier centers.

\begin{lemma}[Single-block nonresonance]
	\label{lem:qp-single-block}
	For all sufficiently small $\varepsilon$,
	uniformly in $a\ge0$ and
	$\theta\in\Theta_\varepsilon$, one has
	\begin{equation}\label{eq:qp-single-block}
		\mathbb P\{\omega:a\text{ is not good}\}
		\le p_\varepsilon,
	\end{equation}
	where
	\begin{equation}\label{eq:qp-single-block-bound}
		\begin{aligned}
			p_\varepsilon
			&\leq C\widetilde N2^{4\widetilde M+4}
			\left(2\varepsilon^{\alpha/2}\right)^{
				1/(2\widetilde M+1)}\\
			&\le\exp(-\kappa_1L^{1-\mu})
		\end{aligned}
	\end{equation}
	for some constant $\kappa_1>0$.
\end{lemma}

\begin{proof}
	Fix a multi-index $\mathbf n=(n,n')$
	appearing in \eqref{eq:qp-good-center}.
	Set $c_j=n_j-n_j'$ and define
	$$
	P_{\mathbf n,\theta}(\omega)
	=\sum_{j\in\mathbb Z}
	c_j\cos(\theta+j\omega).
	$$
	In exponential form,
	$$
	P_{\mathbf n,\theta}(\omega)
	=\frac12\sum_{j\in\mathbb Z}
	(c_je^{\mathrm i\theta}
	+c_{-j}e^{-\mathrm i\theta})
	e^{\mathrm ij\omega}.
	$$
	Since $\Delta(\mathbf n)\le\widetilde M$,
	there are at most $\widetilde M+1$
	nonzero integer $c_j$. Hence
	$P_{\mathbf n,\theta}$ has at most
	$2\widetilde M+2$ nonzero Fourier coefficients.
	
	The Fourier coefficient at frequency $j$ is
	$$
	\widehat P_{\mathbf n,\theta}(j)
	=\frac12\bigl[
	(c_j+c_{-j})\cos\theta
	+\mathrm i(c_j-c_{-j})\sin\theta
	\bigr].
	$$
	Since $\mathbf n\notin\mathcal N$,
	there exists $j$ with $c_j\ne0$.
	At least one of the integers
	$c_j+c_{-j}$ and $c_j-c_{-j}$ is nonzero.
	By the definition of $\Theta_\varepsilon$,
	\[
	\|P_{\mathbf n,\theta}\|_{L^\infty(\mathbb T)}
	\ge
	\max_j|\widehat P_{\mathbf n,\theta}(j)|
	\ge\frac12\varepsilon^{\alpha/2}.
	\]
	Consequently,
	\[
	\frac{\delta}{
		\|P_{\mathbf n,\theta}\|_{L^\infty(\mathbb T)}}
	\le2\varepsilon^{\alpha/2}<1.
	\]
	Applying Lemma~\ref{lem:qp-nazarov-turan}
	with $s\le2\widetilde M+2$, we obtain
	\begin{equation}\label{eq:qp-single-divisor}
		\mathbb P\{
		\omega:|P_{\mathbf n,\theta}(\omega)|<\delta
		\}
		\le
		C(2\varepsilon^{\alpha/2})^{
			1/(2\widetilde M+1)}.
	\end{equation}
	If there is only one nonzero Fourier coefficient,
	the sublevel set is empty, and the estimate
	also holds.
	
	We next count the multi-indices appearing in
	\eqref{eq:qp-good-center}.
	Let $x=\min\operatorname{supp}\mathbf n$.
	Since
	\[
	\operatorname{supp}\mathbf n
	\subset[x,x+\widetilde M]
	\]
	and the support intersects $C_a$, we have
	\[
	x\in A(a,\widetilde N/2+\widetilde M).
	\]
	Thus there are at most $C\widetilde N$
	possible choices of $x$.
	
	For each fixed $x$, the number of monomials
	of degree at most $2\widetilde M+2$ in the
	$2(\widetilde M+1)$ variables
	$q_j,\bar q_j$, $x\le j\le x+\widetilde M$,
	is bounded by
$$
	\binom{4\widetilde M+4}{2\widetilde M+2}
	\le2^{4\widetilde M+4}.
$$
	Together with \eqref{eq:qp-single-divisor},
	the union bound gives
$$
	\mathbb P\{\omega:a\text{ is not good}\}
	\le
	C\widetilde N2^{4\widetilde M+4}
	(2\varepsilon^{\alpha/2})^{
		1/(2\widetilde M+1)}.
$$
	
	Finally, since $\widetilde M=2M \leq 2L^\mu$
	and $\widetilde N=\widetilde M^2$,
	\begin{align*}
		\ln p_\varepsilon
		&\le
		O(\widetilde M+\ln\widetilde N)
		-\frac{\alpha L/2-\ln2}{
			2\widetilde M+1}\\
		&\le CL^\mu-cL^{1-\mu}\\
		&\le-\kappa_1L^{1-\mu},
	\end{align*}
	
	where the last inequality follows from
	$\mu<1/2$.
\end{proof}

\subsection{Construction of barriers and proof of
	Theorem~\ref{thm:quasiperiodic}}
\label{subsec:qp-good-barriers}

As in Section~3, we prescribe the barrier centers
at dyadic scales. Set
\begin{equation}\label{eq:qp-shell-radii}
	R_0=4\widetilde N,\qquad
	R_k=2^kR_0,\qquad
	a_k=R_k-\widetilde N,\qquad k\ge0,
\end{equation}
and define
$$
K=\min\{k\ge0:R_k\ge16\varepsilon T_\varepsilon\}.
$$
Since $T_\varepsilon=\exp(LM/4)$,
\begin{equation}\label{eq:qp-K-estimate}
	K+1\le C(1+\ln T_\varepsilon)\le CLM.
\end{equation}

For $\theta\in\Theta_\varepsilon$, define
$$
G_\varepsilon(\theta)
=
\{\omega\in\mathbb T:
\text{every }a\in\mathscr A_\varepsilon
\text{ is good}\},
$$
where
$$
\mathscr A_\varepsilon
=\{0\}\cup\{a_k:0\le k<K\}.
$$

\begin{lemma}[Common good frequency set]
	\label{lem:qp-good-frequency}
	For every $\theta\in\Theta_\varepsilon$,
	the set $G_\varepsilon(\theta)$ is measurable
	and satisfies
	\begin{equation}\label{eq:qp-good-frequency}
		\mathbb P\bigl(
		\mathbb T\setminus G_\varepsilon(\theta)
		\bigr)
		\le\exp(-cL^{1-\mu})
	\end{equation}
	for some constant $c>0$ and all sufficiently
	small $\varepsilon$.
\end{lemma}

\begin{proof}
	
	By Lemma~\ref{lem:qp-single-block}
	and the union bound,
	\begin{align*}
		\mathbb P\bigl(G_\varepsilon(\theta)^c\bigr)
		&\le
		\sum_{a\in\mathscr A_\varepsilon}
		\mathbb P\{\omega:a\text{ is not good}\}\\
		&\le(K+1)p_\varepsilon\\
		&\le CLM\exp(-\kappa_1L^{1-\mu})\\
		&\le\exp(-cL^{1-\mu}),
	\end{align*}
	where we used \eqref{eq:qp-K-estimate}
	and $\ln(LM)=o(L^{1-\mu})$.
\end{proof}

\begin{proof}[Proof of Theorem~\ref{thm:quasiperiodic}]
	Fix $\theta\in\Theta_\varepsilon$ and
	$\omega\in G_\varepsilon(\theta)$.
	By construction, the potential satisfies
	the local nonresonance conditions at the origin
	and at all prescribed barrier centers
	$a_k$, $0\le k<K$.
	
	Applying Theorem~\ref{thm:local-BNF} with
	$\widetilde M,\widetilde N$, we obtain the
	local normal forms at these centers.
	By \eqref{eq:qp-remainder-smallness},
	the remainder estimate in Section~3 holds:
$$
	C\widetilde N
	\varepsilon^{(\widetilde M+2)/2}
	\le\varepsilon T_\varepsilon^{-3}.
$$
	
	We emphasize that the proofs of
	Lemmas~3.1--3.3 are deterministic.
	They use only the local nonresonance conditions,
	the normal form estimates, mass conservation,
	and the nearest-neighbor hopping structure.
	Therefore, these estimates remain valid for
	the present quasi-periodic potential, with
	$M,N$ replaced by $\widetilde M,\widetilde N$.
	For real coupling coefficients, the same estimates
	hold with their absolute values.
	
	First assume that $\|q(0)\|_{\mathcal H_1}=1$.
	Decomposing the weighted sum into the three
	regions
$$
	|j|\le R_0,\qquad
	R_0<|j|\le R_K,\qquad
	|j|>R_K,
$$
	and applying Lemmas~3.1--3.3, we obtain,
	for $|t|\le T_\varepsilon$,
$$
	\begin{aligned}
		\|q(t)\|_{\mathcal H_1}^2
		&\le
		64+
		8\sum_{k\ge0}
		R_k^2\mathcal M_{>R_k/2}(q(0))\\
		&\quad+C\bigl(
		\widetilde N^3\varepsilon^{1-\alpha}
		+\widetilde N^2\varepsilon
		+\widetilde N^2e^{-\widetilde N}
		\bigr).
	\end{aligned}
$$
	Here the far-field estimate applies because
	$R_K\ge16\varepsilon T_\varepsilon
	\ge16|\varepsilon_1|T_\varepsilon$.
	
	As in Section~3, changing the order of summation
	and using $R_{k+1}=2R_k$ yield
$$
	\begin{aligned}
		\sum_{k\ge0}R_k^2
		\mathcal M_{>R_k/2}(q(0))
		&=
		\sum_{j\in\mathbb Z}|q_j(0)|^2
		\sum_{R_k<2|j|}R_k^2\\
		&\le\frac{16}{3}
		\sum_{j\in\mathbb Z}j^2|q_j(0)|^2\\
		&\le\frac{16}{3}.
	\end{aligned}
$$
	Since $\widetilde N\sim L^{2\mu}$, all the
	error terms tend to zero as $\varepsilon\to0$.
	Hence, for sufficiently small $\varepsilon$,
$$
	\sup_{|t|\le T_\varepsilon}
	\|q(t)\|_{\mathcal H_1}^2
	\le 64+8\cdot\frac{16}{3}+1
	=\frac{323}{3}<11^2.
$$
	By rescaling the solution for general nonzero
	initial data $\|q(0)\|_{\mathcal H_1} \leq 1$, we obtain
	\begin{equation}\label{eq:qp-uniform-bound}
		\sup_{|t|\le T_\varepsilon}
		\|q(t)\|_{\mathcal H_1}
		\le11\|q(0)\|_{\mathcal H_1}.
	\end{equation}
	
	Moreover, since $M=\lfloor L^\mu\rfloor
	\ge L^\mu/2$ for sufficiently large $L$,
	$$
	T_\varepsilon=\exp(LM/4)
	\ge\exp(L^{1+\mu}/8).
	$$
	
	Finally, define
	$$
	G_\varepsilon
	=\{(\theta,\omega)\in\Theta_\varepsilon
	\times\mathbb T:
	\omega\in G_\varepsilon(\theta)\},
	$$
	one sees resonance frequency estimate  \eqref{eq:qp-probability} follows from
	Lemma~\ref{lem:qp-good-frequency}.
	
	Since the barrier centers and their nonresonance
	conditions depend only on $\varepsilon$ and
	the potential, the same set $G_\varepsilon$
	works simultaneously for all admissible initial
	data and coupling coefficients.
\end{proof}

\section*{Author declarations}
\subsection*{AI statement} We confirm that we developed the original mathematical constructions and carried out the initial mathematical calculations for this paper without using AI. After completing the initial draft, we used ChatGPT to edit the manuscript, prepare figures, and check the mathematics. We take full responsibility for all mathematical results presented in this paper.

\subsection*{Conflict of interest}
The authors have no conflicts to disclose.

\subsection*{Author contributions}
All authors contributed to this work.

\subsection*{Data availability}
Data sharing is not applicable to this article as no datasets were
generated or analysed during the current study.

\bibliographystyle{alpha}
\bibliography{DNLS}

@article {AizenmanGraf98,
    AUTHOR = {Aizenman, M. and Graf, G. M.},
     TITLE = {Localization bounds for an electron gas},
   JOURNAL = {J. Phys. A},
  FJOURNAL = {Journal of Physics. A. Mathematical and General},
    VOLUME = {31},
      YEAR = {1998},
    NUMBER = {32},
     PAGES = {6783--6806},
      ISSN = {0305-4470,1751-8121},
   MRCLASS = {82C44 (47B39 47N55 81V70 82D30)},
  MRNUMBER = {1715186},
       DOI = {10.1088/0305-4470/31/32/004},
       URL = {https://doi.org/10.1088/0305-4470/31/32/004},
}

@article {Anderson58,
    AUTHOR = {P.~W. Anderson},
     TITLE = {Absence of diffusion in certain random lattices},
   JOURNAL = {Phys. Rev. (2) },
  FJOURNAL = {Physical Review. Series II},
    VOLUME = {109},
      YEAR = {1958},
    NUMBER = {5},
     PAGES = {1492--1505},
      ISSN = {},
   MRCLASS = {},
  MRNUMBER = {},
       DOI = {10.1103/PhysRev.109.1492},
       URL = {https://doi.org/10.1103/PhysRev.109.1492},
}

@article {CongShiZhang21,
    AUTHOR = {H. Cong  and Y. Shi and Z. Zhang},
     TITLE = {Long-time {A}nderson localization for the nonlinear
              {S}chr\"{o}dinger equation revisited},
   JOURNAL = {J. Stat. Phys.},
  FJOURNAL = {Journal of Statistical Physics},
    VOLUME = {182},
      YEAR = {2021},
    NUMBER = {1},
     PAGES = {Paper No. 10, 22},
      ISSN = {0022-4715,1572-9613},
   MRCLASS = {82B44 (47H40 81Q10)},
  MRNUMBER = {4197411},
       DOI = {10.1007/s10955-020-02677-y},
       URL = {https://doi.org/10.1007/s10955-020-02677-y},
}

@article {DHP25,
    AUTHOR = {De Roeck, W. and Huveneers, F. and
              Pro\'{s}niak, O. A.},
     TITLE = {Long persistence of localization in a disordered anharmonic
              chain beyond the atomic limit},
   JOURNAL = {Comm. Math. Phys.},
  FJOURNAL = {Communications in Mathematical Physics},
    VOLUME = {406},
      YEAR = {2025},
    NUMBER = {7},
     PAGES = {Paper No. 155, 49},
      ISSN = {0010-3616,1432-0916},
   MRCLASS = {82B44 (60K35)},
  MRNUMBER = {4915733},
MRREVIEWER = {Oktay\ K.\ Pashaev},
       DOI = {10.1007/s00220-025-05336-z},
       URL = {https://doi.org/10.1007/s00220-025-05336-z},
}

@article {FlachKrimerSkokos09,
    AUTHOR = {S.~Flach and D.~O. Krimer and Ch.~Skokos},
     TITLE = {Universal spreading of wave packets in disordered nonlinear systems},
   JOURNAL = {Phys. Rev. Lett.},
  FJOURNAL = {Physical Review Letters},
    VOLUME = {102},
      YEAR = {2009},
    NUMBER = {2},
     PAGES = {024101},
      ISSN = {},
   MRCLASS = {},
  MRNUMBER = {},
MRREVIEWER = {},
       DOI = {10.1103/PhysRevLett.102.024101},
       URL = {https://doi.org/10.1103/PhysRevLett.102.024101},
}

@article {Shapiro07,
    AUTHOR = {B.~Shapiro},
     TITLE = {Expansion of a {Bose-Einstein} condensate in the presence of disorder},
   JOURNAL = {Phys. Rev. Lett.},
  FJOURNAL = {Physical Review Letters},
    VOLUME = {99},
      YEAR = {2007},
    NUMBER = {6},
     PAGES = {060602},
      ISSN = {},
   MRCLASS = {},
  MRNUMBER = {},
MRREVIEWER = {},
       DOI = {10.1103/PhysRevLett.99.060602},
       URL = {https://doi.org/10.1103/PhysRevLett.99.060602},
}

@article {WangZhang09,
    AUTHOR = {W. Wang and Z. Zhang},
     TITLE = {Long time {A}nderson localization for the nonlinear random
              {S}chr\"{o}dinger equation},
   JOURNAL = {J. Stat. Phys.},
  FJOURNAL = {Journal of Statistical Physics},
    VOLUME = {134},
      YEAR = {2009},
    NUMBER = {5-6},
     PAGES = {953--968},
      ISSN = {0022-4715,1572-9613},
   MRCLASS = {82B44 (47B80)},
  MRNUMBER = {2518976},
MRREVIEWER = {Masahiro\ Kaminaga},
       DOI = {10.1007/s10955-008-9649-1},
       URL = {https://doi.org/10.1007/s10955-008-9649-1},
}

@incollection {BourgainWang07,
    AUTHOR = {J. Bourgain and W. Wang},
     TITLE = {Diffusion bound for a nonlinear {S}chr\"{o}dinger equation},
 BOOKTITLE = {Mathematical aspects of nonlinear dispersive equations},
    SERIES = {Ann. of Math. Stud.},
    VOLUME = {163},
     PAGES = {21--42},
 PUBLISHER = {Princeton Univ. Press, Princeton, NJ},
      YEAR = {2007},
      ISBN = {978-0-691-12955-6; 0-691-12955-X},
   MRCLASS = {37L60 (35Q55 37K55 82C10 82C44)},
  MRNUMBER = {2333206},
MRREVIEWER = {C.\ Eugene\ Wayne},
}

@article {CongShiWu24,
    AUTHOR = {H. Cong and Y. Shi and X. Wu},
     TITLE = {Long-time {A}nderson localization for the nonlinear random
              {S}chr\"{o}dinger equation on {${\Bbb {Z}}^d$}},
   JOURNAL = {J. Stat. Phys.},
  FJOURNAL = {Journal of Statistical Physics},
    VOLUME = {191},
      YEAR = {2024},
    NUMBER = {9},
     PAGES = {Paper No. 116, 24},
      ISSN = {0022-4715,1572-9613},
   MRCLASS = {82B44 (47B80)},
  MRNUMBER = {4797819},
MRREVIEWER = {Xiaolin\ Zeng},
       DOI = {10.1007/s10955-024-03333-5},
       URL = {https://doi.org/10.1007/s10955-024-03333-5},
}

@article {FKS08,
    AUTHOR = {Fishman, S. and Krivolapov, Y. and Soffer, A.},
     TITLE = {On the problem of dynamical localization in the nonlinear
              {S}chr\"{o}dinger equation with a random potential},
   JOURNAL = {J. Stat. Phys.},
  FJOURNAL = {Journal of Statistical Physics},
    VOLUME = {131},
      YEAR = {2008},
    NUMBER = {5},
     PAGES = {843--865},
      ISSN = {0022-4715,1572-9613},
   MRCLASS = {35Q55 (35R60 47B80 82B44)},
  MRNUMBER = {2398956},
MRREVIEWER = {Helge\ Kr\"{u}ger},
       DOI = {10.1007/s10955-007-9472-0},
       URL = {https://doi.org/10.1007/s10955-007-9472-0},
}

@article {CSZZ,
    AUTHOR = {Cong, H. and Sun, Y. and Zhang, Z. and Zhao, J.},
     TITLE = {Power law long time localization for nonlinear {M}aryland
              model},
   JOURNAL = {J. Differential Equations},
  FJOURNAL = {Journal of Differential Equations},
    VOLUME = {490},
      YEAR = {2027},
     PAGES = {Paper No. 114957},
      ISSN = {0022-0396,1090-2732},
   MRCLASS = {99-06},
  MRNUMBER = {5159140},
       DOI = {10.1016/j.jde.2026.114957},
       URL = {https://doi.org/10.1016/j.jde.2026.114957},
}

@article {CSW25,
    AUTHOR = {Cong, H. and Shi, Y. and Wang, W.},
     TITLE = {Long-time {A}nderson localization for the nonlinear
              quasi-periodic {S}chr\"odinger equation on {$\Bbb Z^d$}},
   JOURNAL = {J. Differential Equations},
  FJOURNAL = {Journal of Differential Equations},
    VOLUME = {422},
      YEAR = {2025},
     PAGES = {306--328},
      ISSN = {0022-0396,1090-2732},
   MRCLASS = {81Q10 (35Q55)},
  MRNUMBER = {4842679},
MRREVIEWER = {Jacob\ D.\ Fillman},
       DOI = {10.1016/j.jde.2024.12.021},
       URL = {https://doi.org/10.1016/j.jde.2024.12.021},
}

@article {SW26,
    AUTHOR = {Shi, Y. and Wang, W.},
     TITLE = {Anderson localized states for the quasi-periodic nonlinear
              {S}chr\"{o}dinger equation on {$\Bbb Z^d$}},
   JOURNAL = {Forum Math. Sigma},
  FJOURNAL = {Forum of Mathematics. Sigma},
    VOLUME = {14},
      YEAR = {2026},
     PAGES = {Paper No. e88, 66},
      ISSN = {2050-5094},
   MRCLASS = {37K55 (37K10 37K45)},
  MRNUMBER = {5081801},
MRREVIEWER = {Zhiyan\ Zhao},
       DOI = {10.1017/fms.2026.10241},
       URL = {https://doi.org/10.1017/fms.2026.10241},
}

@article {SW2026,
    AUTHOR = {Shi, Y. and Wang, W.},
     TITLE = {Anderson localized states for the quasi-periodic nonlinear
              wave equation on {$\Bbb Z^d$}},
   JOURNAL = {J. Math. Pures Appl. (9)},
  FJOURNAL = {Journal de Math\'{e}matiques Pures et Appliqu\'{e}es.
              Neuvi\`eme S\'{e}rie},
    VOLUME = {212},
      YEAR = {2026},
     PAGES = {Paper No. 103914, 42},
      ISSN = {0021-7824,1776-3371},
   MRCLASS = {37K55 (37K10 37K45)},
  MRNUMBER = {5068877},
       DOI = {10.1016/j.matpur.2026.103914},
       URL = {https://doi.org/10.1016/j.matpur.2026.103914},
}

@article {GYZ14,
    AUTHOR = {Geng, J. and You, J. and Zhao, Z.},
     TITLE = {Localization in one-dimensional quasi-periodic nonlinear
              systems},
   JOURNAL = {Geom. Funct. Anal.},
  FJOURNAL = {Geometric and Functional Analysis},
    VOLUME = {24},
      YEAR = {2014},
    NUMBER = {1},
     PAGES = {116--158},
      ISSN = {1016-443X,1420-8970},
   MRCLASS = {82B44 (34A33)},
  MRNUMBER = {3177380},
       DOI = {10.1007/s00039-014-0256-9},
       URL = {https://doi.org/10.1007/s00039-014-0256-9},
}

@article {GZ13,
    AUTHOR = {Geng, J. and Zhao, Z.},
     TITLE = {Quasi-periodic solutions for one-dimensional nonlinear lattice
              {S}chr\"{o}dinger equation with tangent potential},
   JOURNAL = {SIAM J. Math. Anal.},
  FJOURNAL = {SIAM Journal on Mathematical Analysis},
    VOLUME = {45},
      YEAR = {2013},
    NUMBER = {6},
     PAGES = {3651--3689},
      ISSN = {0036-1410,1095-7154},
   MRCLASS = {37K55 (35B15 35Q53 37K45 37K60)},
  MRNUMBER = {3134430},
       DOI = {10.1137/120878434},
       URL = {https://doi.org/10.1137/120878434},
}

@article {LW24,
    AUTHOR = {Liu, W. and Wang, W.},
     TITLE = {Nonlinear {A}nderson localized states at arbitrary disorder},
   JOURNAL = {Comm. Math. Phys.},
  FJOURNAL = {Communications in Mathematical Physics},
    VOLUME = {405},
      YEAR = {2024},
    NUMBER = {11},
     PAGES = {Paper No. 272, 48},
      ISSN = {0010-3616,1432-0916},
   MRCLASS = {35Q55 (35R60 82B44)},
  MRNUMBER = {4814086},
       DOI = {10.1007/s00220-024-05150-z},
       URL = {https://doi.org/10.1007/s00220-024-05150-z},
}

@article {BW08,
    AUTHOR = {Bourgain, J. and Wang, W.},
     TITLE = {Quasi-periodic solutions of nonlinear random {S}chr\"{o}dinger
              equations},
   JOURNAL = {J. Eur. Math. Soc. (JEMS)},
  FJOURNAL = {Journal of the European Mathematical Society (JEMS)},
    VOLUME = {10},
      YEAR = {2008},
    NUMBER = {1},
     PAGES = {1--45},
      ISSN = {1435-9855,1435-9863},
   MRCLASS = {35R60 (35B15 35B25 60H15 82B44)},
  MRNUMBER = {2349895},
MRREVIEWER = {Nikita\ Y.\ Ratanov},
       DOI = {10.4171/JEMS/102},
       URL = {https://doi.org/10.4171/JEMS/102},
}

\end{document}